\documentclass[11pt,a4paper]{article}

\usepackage{jheppub}
\usepackage{physics}
\usepackage{mathtools}
\usepackage{amsmath}
\usepackage{amssymb}
\usepackage{comment}

\usepackage{lmodern}

\newcommand{\PSL}{\text{PSL}(2,\mathbb R)}

\title{
{\fontsize{16.9}{1}\selectfont A unique gravitational dressing for quantum JT gravity
} 
} 
\normalsize\selectfont

\author{Victor Franken,}
\author{Thomas G. Mertens,}
\author{Thomas Tappeiner,}
\author{Bruno de S. L. Torres}

\affiliation{Department of Physics and Astronomy, Ghent University, \\ Krijgslaan 299, 9000 Gent, Belgium}

\emailAdd{victor.franken@ugent.be}
\emailAdd{thomas.mertens@ugent.be}
\emailAdd{thomas.tappeiner@ugent.be}
\emailAdd{bruno.desouzaleaotorres@ugent.be}

\abstract{The description of local dynamics in quantum gravity needs observables to be defined relationally, or dressed, to a physical reference. The choice of gravitational dressing is believed to be highly ambiguous and situation-dependent. In this work, we formulate physically natural assumptions that lead to a unique gravitational dressing in the specific case of 2d JT gravity. The result is a form of radar dressing, which labels a bulk point by the two boundary times at which light rays emanating from it meet the boundary. We present various consequences of this dressing, including the validity of the HKLL reconstruction formula off-shell, covariance of dressed observables under bulk isometries, rigidity of bulk causal relations, and a type II$_{\infty}$ algebra of bulk observables.  Various alternative sets of sufficient conditions for the same dressing are also presented. We discuss other types of geodesic dressing, and explain why they are ruled out by our criteria.
}

\begin{document}
\maketitle

\section{Introduction}

Theories of fully dynamical gravity are generally expected to be diffeomorphism-invariant. This poses a challenge to the definition of local observables, since the ``location'' of a point is not absolute: any bulk point can be sent to any other by the action of an active diffeomorphism. Any notion of local observables in dynamical gravity, therefore, can only be defined relative to other features of the system, such as an asymptotic boundary, or a preferred dynamical field \cite{DeWitt:1962,Giddings:2005id,Dittrich:2006ee,Donnelly:2015hta,Donnelly:2016rvo,Hoehn:2019fsy,Hoehn:2020epv,Giddings:2025xym}. This procedure is called dressing, and the field relative to which bulk points and other dynamical fields can be understood as defining a reference frame.

In quantum gravity, the gravitational field acting as a frame should be promoted to a quantum operator~\cite{Giacomini:2017zju,Vanrietvelde:2018pgb,delaHamette:2020dyi}. This can have an impact on the dynamics of dressed observables, thus providing a framework to understand quantum effects on localized observables in gravity. An important recent incarnation of this idea is the crossed product construction~\cite{Witten:2021unn}, where bulk local observables in the exterior of a black hole are dressed to its ADM mass, which is then promoted to a quantum operator. It was shown that this procedure takes the algebra of matter observables in the black hole patch from a type III factor, in which density matrices and entropies are ill-defined, to a type II$_\infty$ factor where density matrices are well-defined and entropy differences can be computed rigorously. Similar dynamics has been studied in the context of closed universes~\cite{Chandrasekaran:2022cip}, where the ADM mass is replaced by an observer's Hamiltonian defined on some worldline. 

While rich in insights, the modular crossed product construction is defined perturbatively around a fixed background geometry. Promoting this construction to full-fledged dynamical gravity would necessitate an extension of the gravitational dressing prescription that is well-defined at all orders in Newton's constant. As a first step towards this goal, we study the problem of gravitational dressing in quantum JT gravity \cite{Jackiw:1984je,Teitelboim:1983ux,Almheiri:2014cka, Mertens:2022irh}, a solvable model of quantum gravity in two dimensions. In JT gravity, the bulk manifold $\mathcal{M}$ is fixed to AdS$_2$ off-shell, which one can coordinatize by Poincar\'e lightcone coordinates $U,V$ as
\begin{equation}
\label{eq:bg}
    ds^2=-4\,\frac{dU\,dV}{(U-V)^2},
\end{equation}
where $U > V$, and the asymptotic boundary is at $U=V$. The only gravitational degree of freedom of JT gravity is the shape of the regularized wiggly boundary curve \cite{Almheiri:2014cka,Jensen:2016pah,Maldacena:2016upp,Engelsoy:2016xyb}:
\begin{equation}
\label{eq:asymptotic}
    \begin{array}{cc}
        U = F(t)+\epsilon F'(t),  \qquad
        V = F(t)-\epsilon F'(t),
    \end{array}
\end{equation}
where $F:\mathbb{R}\rightarrow \mathbb{R}$ with $F'>0$ is the  Schwarzian mode, and $\epsilon$ is a UV cutoff parameter of the theory.\footnote{All embeddings of the boundary curve are equations that hold to leading order in the limit  $\epsilon\to 0$. For example the respective $\mathrm{PSL}(2,\mathbb{R})$ transformations of the reparameterization $F$ and the spacetime are identified to leading order in $\epsilon$. } Its action reads~\cite{Jensen:2016pah,Maldacena:2016upp,Engelsoy:2016xyb} 
\begin{equation}
\label{eq:action}
    S[F]= -C\int dt \left\{F,t\right\} + S_0\chi(\mathcal{M}),
\end{equation}
where $C\sim 1/G_N$ and $\chi(\mathcal{M})$ is the Euler characteristic of the bulk manifold. This last term is important if one allows for topology change \cite{Saad:2019lba}, but will play no role in this work. The AdS$_2$ background \eqref{eq:bg} and the Schwarzian action \eqref{eq:action} are invariant under the group $\PSL$, which acts on the boundary curve by 
\begin{equation}
    F(t) \mapsto M\cdot F(t) = \frac{aF(t)+b}{cF(t)+d}, \quad \text{where} ~ a,b,c,d\in\mathbb{R} ~ \text{with} ~ ad-bc=1,
\end{equation}
and on bulk points by
\begin{equation}
    (U,V) \mapsto M \cdot (U,V) = (M \cdot U,M \cdot V),
\end{equation}
where $M$ in the equations above corresponds to a group element in $\PSL$. The isometry group $\PSL$ is a subgroup of the group of all diffeomorphisms on $\mathcal{M}$ that fixes the asymptotic structure~\eqref{eq:asymptotic}. This $\PSL$ is treated as a gauged symmetry group in the Schwarzian quantum system, since otherwise one would have a global symmetry in quantum gravity which has been argued on general grounds not to exist \cite{Harlow:2018tng}. This means that an observable correlation function needs to be $\PSL$-invariant, which is an important physical constraint on observables in the theory.

The gravitational dressing on $F$ can be used to localize bulk points by writing their coordinates as functionals of $F$, acting on the labels $\lambda$,
\begin{equation}
    U=U[F;\lambda],\quad V=V[F;\lambda].
\end{equation}
This effectively couples bulk matter fields to the gravitational field and leads to non-trivial effects that strongly depend on the choice of functionals $U[F]$ and $V[F]$. See e.g.~\cite{Blommaert2019,Harlow:2021dfp,Nitti:2024iyj} for related discussions.

In this note, we establish sufficient conditions to bootstrap a precise and unique gravitational dressing in JT gravity. We arrive at $U[F;\lambda]=F(g(\lambda)),\, V[F;\lambda]=F(\tilde{g}(\lambda))$ for some real functions $g,\tilde{g}$, which can be interpreted as a radar-like dressing that fixes a bulk point by shooting past and future-directed lightrays towards the boundary, as shown in Figure~\ref{fig:dressout} below. This exact dressing was used to describe quantum-gravitational effects on local probes in JT gravity in a series of works~\cite{Blommaert2019,Mertens:2019bvy, Blommaert:2020yeo, DeVuyst:2022bua, Mertens:2025rpa,Franken:2026bff,Franken:2026lgp}. Null dressings have also been studied in higher dimensions in~\cite{Hamilton:2005ju,Hamilton:2006az,Engelhardt:2016wgb,Engelhardt:2016vdk,Giddings:2019wmj,Hernandez-Cuenca:2020ppu,Frob:2021ore,Sivaramakrishnan:2025srr}.

While our argument is simple, we believe the explicit construction is worth establishing. Our note is organized as follows. In \textbf{section \ref{sec:dressing}} we write down our three physical assumptions. \textbf{Section \ref{s:result}} then presents our argument for uniqueness. In \textbf{section \ref{sec:Prop}} we collect a wide list of physically important consequences that follow from this. In particular,
\begin{enumerate}
    \item[\ref{s:hkll}\color{blue}.] The HKLL reconstruction formula~\cite{Hamilton:2005ju,Hamilton:2006az} is valid off-shell and the dressing introduces a holographic UV-IR relation. 
    \item[\ref{sec:SL2R}\color{blue}.] The dressing is $\PSL$-covariant, and well-defined in the infinite temperature limit of thermal states.
    \item[\ref{sec:causal}\color{blue}.] Although the notion of bulk point becomes fuzzy, the causal relation between points is well-defined.
    \item[\ref{sec:invert}\color{blue}.] The dressing is invertible at the quantum level: it is a bijection between pairs of boundary times and bulk points.
    \item[\ref{sec:reorientation}\color{blue}.] A change of dressing labels $g(\lambda)\mapsto \varphi(g(\lambda))$ is equivalent to introducing a time-dependent coupling $C\mapsto C \varphi'$ in the Schwarzian action~\eqref{eq:action}.
    \item[\ref{sec:modular}\color{blue}.] The algebra of dressed bulk observables is a type II$_{\infty}$ factor that transitions to a type III factor when the dressing becomes classical at $C=\infty$.
    \item[\ref{sec:crossed}\color{blue}.] The dressing generates a conformal Killing vector in the bulk, which is necessary for embedding our setup in the modular crossed product construction~\cite{Sorce:2024zme}.
\end{enumerate}
\textbf{Section \ref{s:alternatives}} and the \textbf{appendices \ref{app:SL2R}} and \textbf{\ref{app:4assumptions}} contain logical converses of our arguments, where we take different sets of assumptions (namely, either \ref{s:hkll} or \ref{sec:SL2R} or \ref{sec:causal}, \ref{sec:reorientation} or \ref{sec:crossed} in the list of properties above) that also lead to the same unique dressing. These can be viewed as alternative approaches that might appeal to some readers. \textbf{Section \ref{s:otherdres}} and \textbf{appendix \ref{app:other}} collect other explicit geodesic dressing prescriptions in JT gravity, where we highlight for each of them which physically desirable properties they violate. We present an outlook and some implications in our concluding \textbf{section \ref{s:concl}}.

\section{Our physical conditions for gravitational dressing}
\label{sec:dressing}
We present our main three requirements for a physical gravitational dressing that we will leverage in the section to bootstrap a unique dressing prescription:

\begin{itemize}
\item 
We assume a \textbf{dressing defined purely by the gravitational sector}. By this, we mean that the reference frame is defined exclusively in terms of gravitational degrees of freedom, and no other fields. In principle, one may choose to dress observables to gravity, bulk matter fields and/or any additional features of the system. We restrict to a purely gravitational dressing as a minimal choice, and to make the construction independent of the choice of any matter fields.\footnote{There is no privileged matter field present in JT gravity; the dilaton field is part of the gravity sector. Generally, dressing to bulk matter fields \cite{Marolf:2015jha} leads to a state-dependent gravitational dressing in \emph{quantum} gravity, since the matter field background is not even turned on for all states, as emphasized in \cite{Donnelly:2016rvo}.} 
\item
We assume our theory is \textbf{holographic}, meaning that the entire dynamics of our dressing is given in terms of boundary data. Combined with our previous assumption, this reduces to a dressing that is defined exclusively in terms of the Schwarzian configuration $F$.
More explicitly, a dressing will be a map 
that, for every Schwarzian configuration $F$, takes a label $\lambda$ (made of boundary times, bulk proper distances,...) and sends it to a bulk point relative to the boundary:
\begin{align}
\begin{split}
   \lambda \mapsto p[F;\lambda]=\left(U=U[F;\lambda],V=V[F;\lambda]\right).
\end{split}
\end{align}
Restricting to the Poincaré patch of AdS gives $U[F;\lambda]>V[F;\lambda]$.

We focus on dressing of \emph{local} observables. Whether non-local objects such as the length of the ER bridge~\cite{Yang:2018gdb,Iliesiu:2021ari} should be built from dressed local quantities or treated as a global operator as a whole is ambiguous in quantum gravity. 

\end{itemize}
Already with these two constraints, we can write down more explicitly the requirement of bulk diff-invariance of dressing constructions. Diff-invariance of a physical bulk point corresponds to the following property in chiral coordinates
\begin{equation}
\label{eq:simple}
     \text{diff}_{\text{small}} \cdot (U[F;\lambda],V[F;\lambda]) = (U[F;\lambda],V[F;\lambda]),
\end{equation}
where we denoted by $\text{diff}_{\text{small}}$ an arbitrary small diffeomorphism, i.e. a diffeomorphism that acts trivially on the holographic boundary $\partial \mathcal{M}$. More generally,
\begin{equation}
\label{eq:holography}
    \text{diff}_{\text{small}} \cdot p[F;\lambda] = p[F;\lambda] .
\end{equation}
\begin{itemize}
\item
Finally, we impose \textbf{background independence}, which is made manifest by the requirement that there be no preferred choice of coordinates in the definition of the dressing. We used Poincaré null coordinates ($U,V)$ to describe the construction above, but our recipe should be independent of that choice. One could for instance use the black hole patch coordinates $(\tilde{u},\tilde{v})$ instead, $U=\frac{\beta}{\pi}\tanh\left(\frac{\pi}{\beta} \tilde{u}\right)$, $V=\frac{\beta}{\pi}\tanh\left(\frac{\pi}{\beta} \tilde{v}\right)$.
In this background, the boundary curves lies at $\tilde{u}=\tilde{v}=f(t) \equiv \frac{\beta}{\pi}\tanh^{-1}\left(\frac{\pi}{\beta} F(t)\right)$. Background independence in the sense stated above then imposes that the dressing prescription is the same in the $(U,V,F)$ as in the $(\tilde{u},\tilde{v},f)$ coordinates, i.e. the functional dependence of $U,V$ on $F$ is the same as that of $\tilde{u},\tilde{v}$ on $f$.

More generally, for a general boundary preserving diffeomorphism diff, the dressing should satisfy\footnote{It will be sufficient for us to restrict to true diffeomorphisms preserving the initial choice of patch, although more general coordinate changes such as the one above can also be considered. Further we restrict to boundary time orientation preserving diffeomorphisms to preserve the condition $F'(t) > 0$.}
\begin{equation}
\label{eq:bckindep}
    \boxed{
        \text{diff} \cdot p[F;\lambda] = p[\,\text{diff}\vert_{\partial\mathcal{M}}\cdot F;\lambda]},
\end{equation}
which reduces to Equation~\eqref{eq:holography} for small diffeomorphisms (that are trivial at the boundary $\partial \mathcal{M}$), but extends it in a non-trivial way to large diffeomorphisms. The condition~\eqref{eq:bckindep} boils down to imposing that gravitationally dressed bulk points be covariant objects under general diffeomorphism, as any other operator.

Since a reparameterization $F\mapsto \text{diff}\vert_{\partial\mathcal{M}}\circ F$ corresponds to a change of state in the Schwarzian theory, one can interpret background independence equivalently as state-independence of gravitational dressing for quantum operators.
\end{itemize}

\section{Main result: proof of uniqueness}
\label{s:result}
We now show that imposing diffeomorphism invariance, holographic dressing to $F$, and background independence singles out a unique dressing. Chiral transformations
\begin{equation}
    (U,V) \to (\varphi(U),\varphi(V)),
\end{equation}
where $\varphi$ is a real monotonic function, are large diffeomorphisms. Any diffeomorphism preserving the asymptotic boundary can be written as the composition of a small diffeomorphism, that leaves the boundary invariant, and a chiral transformation of the form above.\footnote{One can verify this explicitly as follows. Let $\psi$ be a boundary-preserving diffeomorphism. Then, its restriction to the boundary $\psi\vert_{\partial \mathcal{M}}$ yields a diffeomorphism on $\partial \mathcal{M}$. Since $\partial M$ is one-dimensional, $\psi\vert_{\partial \mathcal{M}}$ is defined by just one function $\varphi$ of a single variable. The asymptotic boundary is defined by $U=V$, such that in terms of the Poincar\'e time $T$ at the boundary one has $\psi(U,V)\vert_{\partial\mathcal{M}} = \psi(T,T) = (\varphi(T),\varphi(T))$. Now, define the chiral diffeomorphism $\Phi = (\varphi \times \varphi)$ and let $\phi = \psi \circ \Phi^{-1}$. Then, by construction, $\phi$ is a small diffeomorphism since $\phi(T,T) = \psi(\varphi^{-1}(T),\varphi^{-1}(T)) = (T,T)$, and one can write $\psi$ explicitly as $\psi = \phi \circ \Phi$, yielding the desired decomposition. }

\begin{figure}[ht]
    \centering
    \includegraphics[width=0.25\linewidth]{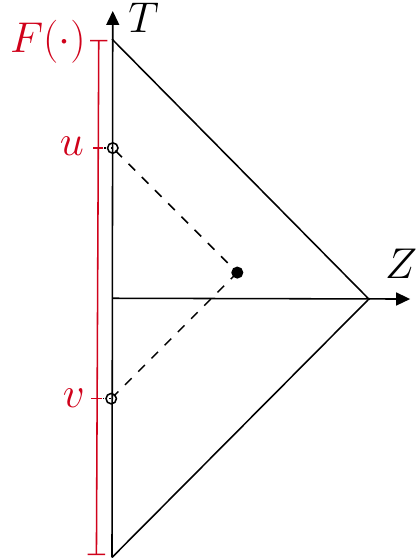}
        \caption{For a given off-shell reparametrization $F(\cdot)$, the gravitational dressing of a point to the boundary is $U=F(u), \,V=F(v)$.
        \label{fig:dressout}}
\end{figure}

Background independence~\eqref{eq:bckindep}, coupled with diff-invariance~\eqref{eq:simple}, implies the functional constraint in terms of dressed null coordinates
\begin{equation}
\label{eq:chiral}
\varphi \cdot U[F,\lambda] = U[\varphi\circ F,\lambda], \quad \varphi \cdot V[F,\lambda] = V[\varphi\circ F,\lambda],
\end{equation}
for all monotonic $\varphi$ (with $\dot{\varphi} \geq 0$) and all $F$. For this class of diffeomorphisms, the action on the lightcone coordinates $U$ and $V$ is simply $\varphi\cdot U=\varphi(U)$ (similarly for $V$). Now take $\varphi = F^{-1}$, which is an admissible diffeomorphism action since $F$ is a clock and its inverse is also monotonic. Then, by Eq.~\eqref{eq:chiral} we have
\begin{equation}
F^{-1} \cdot U[F,\lambda] = U[\mathbf{1},\lambda],
\end{equation}
where $\mathbf{1}$ simply denotes the identity function, $f(x)=x$. The RHS now is just some function of the labels $\lambda$ that is crucially independent of $F$. Let us call such function $g(\lambda)$. We can then conclude that 
\begin{equation}
\label{eq:deri}
F^{-1} \cdot U[F,\lambda] = g(\lambda) \,\, \Leftrightarrow \,\, U[F,\lambda] = F(g(\lambda)).
\end{equation}
The exact same argument will lead to an analogous result for $V$, resulting in a dressing that only depends on two numbers $u=g(\lambda)$ and $v=\tilde{g}(\lambda)$ defined in terms of arbitrary functions $g$ and $\tilde g$ of the boundary labels. This gives the unique functional solution:
\begin{equation}
\label{eq:finaldre}
\boxed{
    U[F;\lambda]=F(u),\quad V[F;\lambda]=F(v)},
\end{equation}
which is nothing but the radar dressing used in \cite{Blommaert2019,Mertens:2019bvy,Blommaert:2020yeo,DeVuyst:2022bua,Liu:2024qnh,Tierz:2026iww,Mertens:2025rpa,Franken:2026bff,Franken:2026lgp}. The two numbers $u$ and $v$ (with $u>v$) can then be interpreted as the two boundary times where the future- and past-directed lightrays emanating from the bulk point in question intersect the boundary; see Fig.~\ref{fig:dressout}. 

This simple proof is the main finding of this paper. In the remainder, we will discuss all of its salient properties and then discuss alternative sufficient conditions that also allow one to bootstrap a unique gravitational dressing.

\section{Properties of radar dressing at the quantum level}
\label{sec:Prop}

Having singled out a preferred dressing in terms of the Schwarzian mode of JT gravity, let us now elaborate on the the implications of the quantization of $F$ for dressed observables. 

The radar dressing has a number of interesting properties. In particular, we show below how the geometric properties of the dressing in every configuration $F$ lead to physically important properties of the gravitational path integral.

\subsection{HKLL bulk reconstruction}
\label{s:hkll}
The HKLL reconstruction formula \cite{Hamilton:2005ju, Hamilton:2006az,Kabat:2011rz,Lowe:2008ra} for a 2d scalar bulk field $\hat{\phi}$ in terms of the smearing kernel $K_g$ and the dual boundary operators $\mathcal{O}^b_\Delta$ is given by
\begin{equation}
\label{eq:hkllfirst}
\hat{\phi}(x=(U,V)) = \int_{\partial \mathcal{M}} dt\,K_g(U,V\vert F) \mathcal{O}^{\partial}_{\Delta}(F).
\end{equation}
For a massless scalar in AdS$_2$, the smearing kernel is $K_g(U,V\vert F) = \frac{1}{2}\Theta(V<F<U)$, and hence
\begin{equation}
\label{eq:HKLL}
\hat{\phi}(U,V) = \frac{1}{2}\int_{V}^{U} dF \,\mathcal{O}^{\partial}_{\Delta=1}(F)= \frac{1}{2}\int_{v}^{u} dt \,\mathcal{O}^{\partial}_{\Delta=1}(t),
\end{equation}
where in the second equality we changed coordinates to the preferred frame $t$, and denoted by $u,v$ the boundary times $u=F^{-1}(U)$ and $v=F^{-1}(V)$ corresponding to the Poincar\'e times $U,V$ through $F(t)$. If we reconstruct our bulk point $x=(U,V)$ using a generic reconstruction map $U[F,\lambda]$ and $V[F,\lambda]$, we would write
\begin{equation}
\label{eq:hkllfinal}
\hat{\phi}(U[F,\lambda],V[F,\lambda]) = \frac{1}{2} \int_{F^{-1}\cdot V[F,\lambda]}^{F^{-1}\cdot U[F,\lambda]} dt \,\mathcal{O}^{\partial}_{\Delta=1}(t).
\end{equation}
The last expression is now explicitly dependent on the specific choice of clock $F$, and the boundary times are no longer the corresponding preferred boundary times, i.e. the reconstruction formula is no longer intrinsic in the preferred frame. The only exception is if $U=F(u)$ and $V=F(v)$, which is our dressing. 
We conclude that demanding the HKLL reconstruction formula \eqref{eq:hkllfinal} to make sense in any frame leads uniquely to the radar dressing \eqref{eq:finaldre}. This derivation is essentially equivalent to background independence in the sense of Section~\ref{s:result}, which led to the same relation \eqref{eq:deri}.

A corollary of demanding the HKLL formula \eqref{eq:hkllfinal}, is that the extrapolate holographic dictionary \cite{Banks:1998dd} is automatically satisfied. Indeed, the Poincar\'e extrapolate dictionary $\mathcal O^\partial_\Delta(T)=\lim_{Z\to0}Z^{-\Delta}\phi(T,Z)$ becomes
\begin{equation}
\label{eq:extrapol}
     \lim_{v\to u}\left(\frac{u-v}{2}\right)^{-\Delta}\hat{\phi}\left(U=F(u),V=F(v)\right)
     =F'(u)^{\Delta}\,\mathcal O^\partial_\Delta\left(F(u)\right)\equiv\mathcal O^\partial(u),
\end{equation}
where $\mathcal O^\partial(u)$ is the boundary operator at boundary time $u$.

Another feature that is immediately apparent from the connection to HKLL reconstruction is the manifestation of a UV-IR correspondence through this choice of dressing. The UV-IR relation is believed to be a general feature of holographic quantum gravity \cite{Susskind:1998dq}. The radar dressing satisfies it: deep bulk physics corresponds to boundary times $u \gg v$, thus probing IR physics on the boundary. Such a property is not present for all dressings; for instance, spacelike geodesic dressings do not exhibit this property.

\subsection{\texorpdfstring{${\PSL}$}{PSL(2,R)}-covariance of bulk quantum operators}
\label{sec:SL2R}

\begin{figure}[ht]
    \centering
    \includegraphics[width=0.45\linewidth]{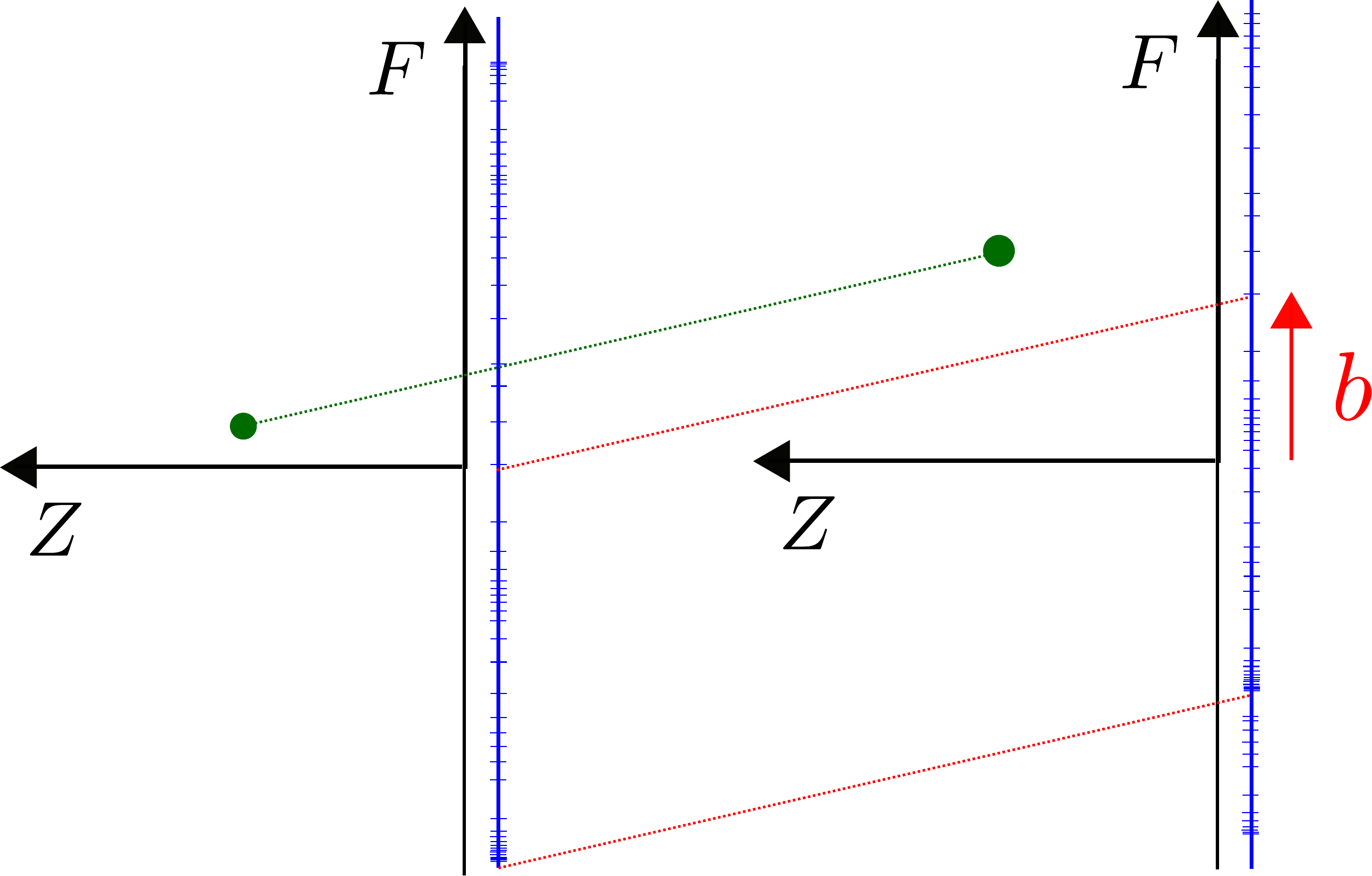}
        \caption{Boundary M\"obius transformations of $F(t)$ lead to moving the corresponding bulk point by the same isometry transformation. Here we illustrate this with the subgroup $F(t) \to F(t) +b$, moving the reconstructed bulk point (green) up by the same amount.
        \label{FigMobius}}
\end{figure}

The condition of background independence \eqref{eq:bckindep} implies a crucial property of dressings, which is $\PSL$-covariance for every $F$,
\begin{equation}
\label{eq:SL2R}
\boxed{
    M\cdot p[F;\lambda] = p[M\cdot F;\lambda] ,\quad \forall M\in \PSL}.
\end{equation}
This contains the information that an isometry moves the boundary clock and the reconstructed point in the bulk in the same way (see Fig.~\ref{FigMobius} for an example).

Now consider a bulk matter field operator $O(x)$. This operator is first dressed using our dressing map: $O[x=p[F;\lambda]]$. Upon quantization of the clock $F$, this becomes an operator in the quantum gravitational theory. Quantum expectation values can then be computed e.g. by a Euclidean path integration: 
\begin{equation}\label{eq:generalnptfunction}
    \langle O_1O_2 \hdots O_n\rangle \equiv \frac{1}{Z} \int_{\mathrm{Diff }S^1/\PSL}\mathcal DF~e^{-S[F]}~ \langle\prod_{i=1}^{n}O_i(p[F;\lambda_i])\rangle_{\text{\tiny QFT}},
\end{equation}
where we abbreviated $O_i \equiv O_i(\lambda_i)$. The domain of integration $\mathrm{Diff }S^1/\PSL$ corresponds to the set of diffeomorphisms $f(\tau)$ on the Euclidean circle, which emerges once the Schwarzian mode $F$ is parametrized in Euclidean signature by $F(\tau) = \tan(\frac{\pi}{\beta}f(\tau))$, with $f(\tau+\beta)=f(\tau)+\beta$. This corresponds to the thermofield double state at inverse temperature $\beta$. On the RHS of Eq.~\eqref{eq:generalnptfunction}, the operators are first computed as a matter QFT expectation value, and then inserted in the Schwarzian path integral. It is crucial in this construction that the dressing is fixed \emph{before} path integral quantization. The main motivation for this is for the dressing to be state-independent: 
imposing conditions on the dressing based on ensemble averages, for example, would make it explicitly state-dependent. 

Under $\PSL$, dressed operators should correspondingly transform as\footnote{If one starts with a matter field in a non-trivial tensor representation, the tensor factors can be compensated as follows. Taking $U \to M \cdot U, V \to M \cdot V$, the field transforms as a tensor of weight $h,\bar{h}$ with explicit tensor factor
\begin{equation}
\left(\frac{dU}{dU_0}\right)^h\left(\frac{dV}{dV_0}\right)^h O_{h,\bar{h}} = \frac{1}{(cU_0+d)^{2h}(cV_0+d)^{2\bar{h}}} O_{h,\bar{h}}.
\end{equation}
This is compensated precisely by additional factors of $F'(U_0)^{-h} F'(V_0)^{-\bar{h}}$, to obtain scalar transformation behavior in the tensor indices.}  
\begin{equation}
\label{eq:covop}
 O[x=p[F,\lambda]] \to O[x= M \cdot p[F;\lambda]].
\end{equation}
 $\PSL$-invariance of the total insertion in the Schwarzian path integral is required in order for the $n$-point bulk correlator to be an observable in the full theory, since $\PSL$ is the bulk isometry group which is gauged in quantum gravity.
Performing the substitution $F\to M \cdot F$ in the Schwarzian path integral leaves the action and path integral measure invariant, and maps the computation to
\begin{align}
\frac{1}{Z} \int_{\mathrm{Diff }S^1/\PSL}\mathcal DF~e^{-S[F]}~\langle\prod_{i=1}^{n}O_i( p[M \circ F;\lambda_i])\rangle_{\text{\tiny QFT}}.
\end{align}
Using the dressing prescription \eqref{eq:SL2R}:
\begin{align}
\frac{1}{Z} \int_{\mathrm{Diff }S^1/\PSL}\mathcal DF~e^{-S[F]}~\langle\prod_{i=1}^{n}O_i(M \cdot p[F;\lambda_i])\rangle_{\text{\tiny QFT}}.
\end{align}
By \eqref{eq:covop}, this is just the correlator of the $\PSL$-image of each of the operators. This QFT correlator is $\PSL$-invariant, and hence we obtain back our starting point:
\begin{align}
\frac{1}{Z} \int_{\mathrm{Diff }S^1/\PSL}\mathcal DF~e^{-S[F]}~ \langle\prod_{i=1}^{n}O_i(p[F;\lambda_i])\rangle_{\text{\tiny QFT}}.
\end{align}
We conclude that \emph{$n$-point bulk correlation functions as insertions in the Schwarzian path integral are $\PSL$-invariant, due to each single dressed operator being $\PSL$-covariant} as in \eqref{eq:covop} with \eqref{eq:SL2R}. 

Some comments are in order:
\begin{itemize}
\item
It is crucial that in our construction we realize overall $\PSL$-invariance by starting with individual dressed operators. An alternative way to realize $\PSL$-invariance of a dressed correlator is to just integrate the end result over all $\PSL$ images, but this procedure would not correspond to a correlator of a product of individually defined operators.
\item
A general background change, parametrized by the monotonic chiral function $\varphi(.)$, leads instead to
\begin{align}
\frac{1}{Z} \int_{\mathrm{Diff }S^1/\PSL}\mathcal DF~e^{-S[F]}~\langle\prod_{i=1}^{n}O_i(\varphi \cdot p[F;\lambda_i])\rangle_{\text{\tiny QFT}}.
\end{align}
Using \eqref{eq:chiral}, we can then do again a substitution in the Schwarzian path integral. However, in the general case, neither the Schwarzian action nor the measure are invariant. Instead, this change implements a change of gravitational state. E.g. if $\varphi(t) = \frac{\beta}{\pi}\tanh \frac{\pi}{\beta}t$, we would change from the ground state to the thermal state.
\end{itemize}

\subsection{Bulk causality}
\label{sec:causal}

On every configuration $F$, a dressed point is always causally connected to the boundary curve,
\begin{equation}
\label{eq:causalityUV}
    F(-\infty)<V[F;\lambda]<U[F;\lambda]<F(+\infty).
\end{equation}
This property immediately extends to the quantum level: the boundary has a well-defined and fixed causal diamond $D(\partial\mathcal{M})$,\footnote{By the causal diamond of a curve $\gamma$, we mean the set of all bulk dressed points $p(\lambda)$ that can be reached via future-oriented causal curves that both begin and end in $\gamma$.}
which is just the classical causal diamond of the boundary. If Equation~\eqref{eq:causalityUV} was violated, path integration over $F$ would make this causal region fuzzy. Moreover, all dressed points lie in the classical causal diamond of the boundary:
$p(\lambda) \in D(\partial\mathcal{M}), \quad \forall \lambda$.

We can interpret this as a manifestation, beyond the semiclassical limit, of the timelike tube theorem~\cite{Borchers1961,osti_4665531,Strohmaier:2023opz} which states that the algebra of observables on the boundary $\mathcal{A}_{\rm bdy}$ is equal to the algebra of bulk observables in the domain of dependence of the boundary $\mathcal{A}_{\rm R}$, described in a bit more detail in Subsection~\ref{sec:modular}. Imposing this beyond the semiclassical limit implies that there is a well-defined notion of the causal region $D(\partial\mathcal{M})$ and that all observables reconstructed from the boundary theory must have support in $D(\partial\mathcal{M})$, even though the dressing induces quantum effects on the geometry. Our dressing satisfies this explicitly off-shell.

In fact, a stronger form of causality follows from our radar dressing. The causal relation between bulk points is $F$-independent and thus fixed at the quantum level. This is guaranteed by the fact that
\begin{equation}
     \left(U[F;\lambda]-U[F;\lambda']\right)\left(V[F;\lambda]-V[F;\lambda']\right)
\end{equation}
has a definite sign at fixed $\lambda,\lambda'$. Although the notion of location of a point can fluctuate, the causal relation between points is still well-defined, and sharp.\footnote{We anticipate that this might change beyond the Schwarzian disk (at finite $S_0$). In UV-complete theories of gravity, like string theory, one expects fuzziness at the Planck or string scale~\cite{Lowe:1995ac,Herderschee:2025nsb,Gesteau:2024rpt}.}

\subsection{Invertibility of the reconstruction map}
\label{sec:invert}

In general, bulk reconstruction maps are not globally invertible. This means in our language multiple labels $\lambda$ can point to the same bulk point. Such a degeneracy is generally undesirable and causes a breakdown of the procedure around those points. One prototypical way in which this can happen is if there is a strong gravitational object which causes lensing of rays around it. Having an invertible reconstruction map at the quantum level is a strong condition, as one must guarantee nondegeneracy of the dressing for \emph{any} off-shell metric configuration in the path integral ensemble of interest. 

The radar dressing map \eqref{eq:finaldre} is invertible within the region of interest (the Poincar\'e patch at zero temperature; the black hole patch at finite temperature) for any off-shell choice of clock $F(t)$, since the clock function $F$ itself is invertible.

\subsection{Frame reorientation and clock relabeling}
\label{sec:reorientation}

A transformation $F\mapsto F\circ \varphi$ corresponds to a clock relabeling, or to a ``frame reorientation" in the language of~\cite{Carrozza:2022xut,Goeller:2022rsx}. For example, $F \mapsto F \circ 2\cdot\mathbf{1}$, where $\mathbf{1}$ is the trivial map, is a reorientation that speeds up the $t$-clock by a factor of $2$. We can in generality relate the dressing of a point in the new frame to its dressing in the old frame by
\begin{equation}
\label{eq:reorientation}
    p[F\circ\varphi; \lambda] = p[F; \mathcal{L}_\varphi[F](\lambda)].
\end{equation}
In general, the function $\mathcal{L}_{\varphi}$ depends on $F$. On the other hand, if we assume that $\mathcal{L}_{\varphi}$ is independent of $F$, as in our radar dressing case, we have the explicit expressions $\mathcal{L}_u = g^{-1}\circ U[\varphi]$ and $\mathcal{L}_v = g^{-1}\circ V[\varphi]$, and we can derive an interesting relation as follows. Consider an $n$-point correlation function at separated points transformed according to some prescribed function $\mathcal{L}_{\varphi^{-1}}$. We then have consecutively:
\begin{align}
\langle O(\mathcal{L}_{\varphi^{-1}}(\lambda_1))\hdots O(\mathcal{L}_{\varphi^{-1}}(\lambda_n)) \rangle &= \frac1{Z}\int\mathcal DF\,e^{-S[F]}\, \langle\prod_i O(p[F ;\mathcal{L}_{\varphi^{-1}}(\lambda))\rangle_{\text{\tiny QFT}} \\
&= \frac1{Z}\int\mathcal DF\,e^{-S[F]}\, \langle\prod_i O(p[F\circ \varphi^{-1};\lambda])\rangle_{\text{\tiny QFT}} \\
&= \frac1{Z}\int\mathcal DF\,e^{-S[F\circ \varphi]}\, \langle \prod_i O(p[F;\lambda])\rangle_{\text{\tiny QFT}} \\
&= \langle O(\lambda_1)\hdots O(\lambda_n) \rangle_{\varphi'}e^{-\int d\tau \{\varphi,\tau\}}.
\end{align}
The last line represents a Schwarzian path integral where the proper time coordinate has been reparametrized by the following identity
\begin{equation}
\int d\tau \{F \circ \varphi,\tau\} = \int d\tau \left[ \{\varphi,\tau\} + \varphi'^{2}\{F,\varphi\} \right] = \int d\varphi \,\varphi'(\tau(\varphi))\{F,\varphi\} + \int d\tau \{\varphi,\tau\}.
\end{equation}
The result is a Schwarzian path integral with a time-dependent coupling constant $\varphi'(\tau(\varphi))$.
Hence changing a correlator by transforming its labels, can be interpreted as changing the time flow of the boundary proper time $\tau$ by including a time-dependent coupling constant.

\subsection{The algebra of bulk observables is type II\texorpdfstring{$_{\infty}$}{}}
\label{sec:modular}

We can define smeared dressed operators in the black hole exterior region as
\begin{equation}
    \hat{\phi}(f)=\int_{v<u}du\,dv\,f(u,v)\,\hat{\phi}(u,v),
\end{equation}
with $f$ smooth and compactly supported on $\{v<u\}$, and $\hat{\phi}(u,v)$ is the dressed bulk matter field \eqref{eq:hkllfirst}. 
Taking the boundary limit leads to the extrapolate dictionary and produces the ``dressed'' boundary operators \eqref{eq:extrapol}: $F'(u)^{\Delta}\,\mathcal O^\partial_\Delta\left(F(u)\right)\equiv\mathcal O^\partial(u)$. Within the algebra generated by these operators, are also included all operators produced in OPEs. In particular, this means
\begin{align}
\label{eq:OPE}
F'(t_1)^{\Delta}\,\mathcal O^\partial_\Delta\left(F(t_1)\right)F'(t_2)^{\Delta}\,\mathcal O^\partial_\Delta\left(F(t_2)\right) &\sim \left(\frac{F'(t_1)F'(t_2)}{(F(t_1)-F(t_2))^2}\right)^{\Delta} + \hdots\nonumber \\
&\sim \frac{1}{(t_1-t_2)^{2\Delta}} + \frac{\Delta}{6}\{F,t_2\}\frac{1}{(t_1-t_2)^{2\Delta-2}} + \hdots \nonumber\\
&\sim \frac{1}{(t_1-t_2)^{2\Delta}} - \frac{H_R}{C}\frac{\Delta/6}{(t_1-t_2)^{2\Delta-2}} + \hdots
\end{align}
Hence the observables of the black hole exterior include the gravitational Hamiltonian $H_{\rm R}\equiv -C\{F,t\}$.
The algebra of dressed bulk observables in the right exterior of the black hole is therefore the double commutant
\begin{equation}
  \mathcal A_{\rm R}=\big\{e^{i H_R s},\hat{\phi}(f)\big\}''.
\end{equation}
The Hamiltonian $H_{\rm R}$ generates time evolution on the boundary, so boundary operators near the origin are sufficient to generate the whole algebra:
\begin{equation}
    \mathcal{A}_{\rm R} = \left\{e^{i H_R s},e^{i H_R s}\mathcal{O}_{\Delta=1}^{\partial}e^{-i H_R s}\right\}''.
\end{equation}
This is exactly the algebra studied in~\cite{Kolchmeyer:2023gwa} (see also~\cite{Penington:2023dql}), which was shown to be type II$_{\infty}$ at finite $C$ and to be the commutant of the left algebra, $\mathcal{A}_{\rm L}'=\mathcal{A}_{\rm R}$. When $C=\infty$, the gravitational field $F$ freezes to its semiclassical value and the dressing becomes a fixed coordinate system, the operator $H_R$ is no longer produced in \eqref{eq:OPE} (since we divide by infinity), and $\mathcal{A}_{\rm R}$ transitions to a type III algebra. At the non-perturbative level in $S_0$, it is expected that the structure breaks down and that the algebra becomes a type I factor~\cite{Boruch:2024kvv,Iliesiu:2024cnh,Franken:2026lgp}. This has not been shown conclusively in JT gravity with matter, however.

\subsection{Relation to the modular crossed product}
\label{sec:crossed}

The study of bulk subregions and of the emergence of the black hole interior~\cite{Leutheusser:2021frk,Leutheusser:2022bgi} in the semiclassical limit are deeply tied to the concept of a half-sided modular inclusion and the crossed product construction~\cite{Witten:2021unn,Jensen:2023yxy}, relying on the geometric flow generated by the modular Hamiltonian. In JT gravity, the radar dressing defines a bulk geometry through $ds^2 = -\frac{F'(u)F'(v)}{(F(u)-F(v))^2}dudv$. Curves of constant $u-v$ represent timelike worldlines that form integral curves of the unique conformal Killing vector field that is constrained to follow the boundary curve as $u-v\to 0$. This is a necessary condition \cite{Sorce:2024zme} for the resulting modular flow to be interpretable as geometric gravitational dressing in the operator algebraic approaches to quantum gravity \cite{Witten:2021unn,Jensen:2023yxy}. We see this as promising indication that the radar dressing can be seen as extending the modular crossed product construction to the regime of strong fluctuations of the gravitational field in JT gravity. However, we leave the more explicit account of the connection between our dressing and the algebraic description of subregions to future work.

\section{Alternative sufficient conditions for the radar dressing}
\label{s:alternatives}
The geometric features discussed in the previous section appear to be important physical properties of dressed operators after quantization. We view these as implications of the more fundamental assumptions discussed in Section~\ref{sec:dressing}. Interestingly, the radar dressing can be uniquely identified by replacing the background independence assumption of Section~\ref{sec:dressing} by some subsets of the properties discussed above, as follows:\footnote{It might be tempting to think that invertibility (as in Subsection \ref{sec:invert}) and PSL$(2,\mathbb{R})$-covariance of the dressing is sufficient to bootstrap the bulk dressing. However, we can readily write down a counterexample, e.g.
\begin{equation}
\label{eq:invertible}
    U = F(v) + \left(\frac{1}{F(u)-F(v)}+\frac{1}{(u-v)\,F'(v)}\right)^{-1}, \qquad V=F(v),
\end{equation}
which is not our radar dressing, but is PSL$(2,\mathbb{R})$-covariant, always in $D(\partial\mathcal{M})$, and invertible.}
\begin{itemize}
    \item As mentioned in Subsection~\ref{s:hkll}, imposing that the HKLL reconstruction formula~\eqref{eq:HKLL} holds off-shell requires that $F^{-1}\cdot U[F;\lambda]$ and $F^{-1}\cdot V[F;\lambda]$ are $F$-independent. Using the decomposition of a general large diffeomorphism into chiral and small components, this is equivalent to the background-independence condition~\eqref{eq:bckindep} which singles out the radar dressing. 
    \item We show in Appendix~\ref{app:SL2R} that imposing $\PSL$-covariance (Subsection~\ref{sec:SL2R}) and analyticity of the dressing is sufficient to derive the radar dressing. In particular, this assumes that the dressing is well-defined in the functional limit $F(t) \rightarrow 0$. For example, it implies that the dressing stays sensible in a thermal state $F(t)=\frac{\beta}{\pi}\tanh(\frac{\pi}{\beta} f(t))$ in the infinite temperature limit $\beta\rightarrow 0$.
    \item We show in Appendix~\ref{app:4assumptions} that $\PSL$-covariance (Subsection~\ref{sec:SL2R}), causality (Subsection~\ref{sec:causal}), and assuming that frame reorientation only acts on labels (Subsection~\ref{sec:reorientation}) is also sufficient to derive the radar dressing.
    \item It was shown in~\cite{Mertens:2025rpa} that imposing that the dressing generates a geometric modular flow (Subsection~\ref{sec:crossed}), and that its labels are boundary times, is also sufficient to derive the radar dressing uniquely.
\end{itemize}

\section{Comments on the validity of other dressings}
\label{s:otherdres}
Geodesic dressings have been extensively used in the literature~\cite{Heemskerk:2012mn,Almheiri:2017fbd,Goeller:2022rsx}, where one fixes some boundary point and extends into the bulk through geodesics specified in some invariant way. I.e. in \cite{Harlow:2021dfp} an algebra was written down for such dressed observables where the geodesic was specified by some boost angle with respect to the wiggly boundary curve. We present an overview and analysis of some of these dressings in Appendix \ref{app:other}, illustrated in Fig.~\ref{FigNormal}. 
\begin{figure}[ht]
    \centering    \includegraphics[width=0.55\linewidth]{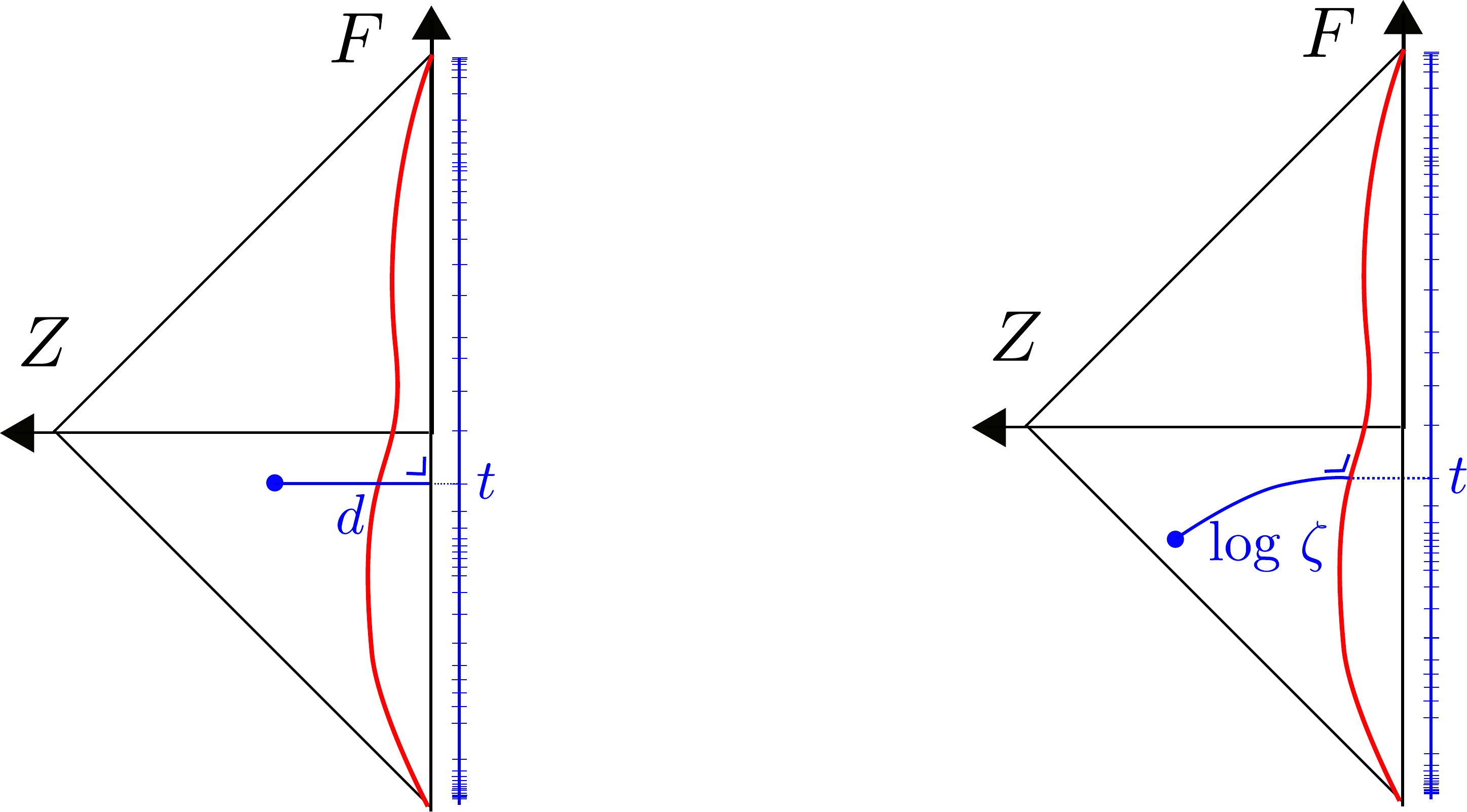}
        \caption{Left: Dressing normal w.r.t. the asymptotic boundary. A bulk point is specified by the boundary time $t$ and the (renormalized) normal length $d$. Right: Dressing normal w.r.t. the wiggly boundary curve. A bulk point is specified by the boundary time $t$ and the (renormalized) bulk length $\log \zeta$ along the unique geodesic that perpendicularly intersects (in Lorentzian signature) the boundary curve at the given time $t$.
        \label{FigNormal}}
\end{figure}

Given that dressings along spacelike geodesics seem like a particularly natural choice, it is instructive to understand how they break the conditions outlined in Section~\ref{sec:dressing}. In particular, we point out that such dressings, when done correctly, violate our assumption of background independence \eqref{eq:bckindep}, and the accompanying off-shell HKLL formula \eqref{s:hkll}. This is demonstrated explicitly for the case of a spacelike geodesic shot orthogonally to the wiggly boundary curve in Appendix~\ref{app:other}. It is also worth noting that such dressing is not globally invertible in the bulk, in contrast to the radar dressing as explained in Subsection \ref{sec:invert}. More specifically, the normal dressing becomes degenerate and breaks down at a geodesic distance $\sqrt{2C/H_{\rm R}(t)}$ away from the boundary, which gets smaller the higher the energy fluctuation $H_{\rm R}(t)$. Depending on one's perspective on what constitutes a good dressing, these features might or might not be an insurmountable problem. It would be interesting to explicitly compute dressed correlation functions with such dressings (explicitly \eqref{eq:normal}) and hopefully extract some physical lessons from it.

\section{Discussion}
\label{s:concl}
In this work, we established a list of sufficient conditions to uniquely characterize the gravitational radar dressing prescription in 2d JT gravity. Here we briefly list some possible directions and implications.

\paragraph{Relation to AdS$_3$/CFT$_2$.} It would be interesting to connect this presentation to the gravitational dressing in AdS$_3$/CFT$_2$ where the full Virasoro algebra was brought to bear \cite{Lewkowycz:2016ukf,Almheiri:2017fbd,Anand:2017dav}. The language is a bit different though, since those approaches work in Euclidean signature and are of course in one dimension higher. The structural similarity between JT and 3d AdS gravity however are suggestive.

\paragraph{Gravitational dressing in quantum cosmology.} In the context of de Sitter JT gravity \cite{Maldacena:2019cbz}, a similar kind of radar dressing can be done with respect to future infinity, see e.g. 
\cite{Blommaert:2020tht}. Similarly to how our dressing connects to the HKLL reconstruction in AdS/CFT~\cite{Hamilton:2005ju,Hamilton:2006az}, the future radar dressing in de Sitter JT gravity naturally connects with bulk reconstruction prescriptions in dS/CFT~\cite{Xiao:2014uea,Parikh:2002py,Blommaert:2020tht,Goldar:2024crc}. This has also appeared in the context of static patch holography~\cite{Franken:2024wmh}. Our derivation and physical assumptions, including the alternatives of the previous section \ref{s:alternatives}, can be directly applied to that context, reinforcing this construction there as well.

\paragraph{Extension to other 2d topological gravity models?} It would be interesting to understand whether other 2d gravity models (such as more general dilaton gravities) also allow a unique characterization of gravitational dressing. In particular, JT gravity at finite cutoff is described by the same degrees of freedom (the boundary clock $F(t)$). Hence, one can imagine following precisely the same argument in those setups. We leave this for future work.

\paragraph{Reconstructing the black hole interior.} We focused our attention on a one-sided dressing, involving just one asymptotic boundary of the AdS$_2$ geometry. It is an interesting problem to generalize our setup to the global black hole geometry with two asymptotic boundaries, and check whether bulk observables in the black hole interior can be reconstructed from the boundary theories. This can be done as follows. In the radar dressing $U=F(g(\lambda)), \,V=F(\tilde{g}(\lambda))$, one can allow the functions $g,\tilde{g}$ to be complex valued. In general, this has no geometric meaning, unless the imaginary part of $g$ and $\tilde{g}$ is $0$ or $\pm\beta/2$.

The eternal maximally extended black hole is described by thermofield double state, were one-sided correlation functions of bulk operators can be brought to the two-sided correlation functions with the analytic continuation
\begin{equation}
    u \mapsto -u \pm i\frac{\beta}{2},\quad v \mapsto -v \pm i\frac{\beta}{2}.
\end{equation}
For the two boundary curves $F_L(t)$ and $F_R(t)$, corresponding to the two pieces of the wiggly boundary, this translates to
\begin{equation}
\label{eq:TFD}
     F(t)\equiv F_L(t)  = F_R\left(-t\pm i\frac{\beta}{2}\right).
\end{equation}
Thus, taking $\Im g,\Im \tilde{g}\in\{0,\pm\beta/2\}$ extends the dressing to the four causal regions. The choice of imaginary part for $g$ and $\tilde{g}$ is selected depending on the causal region. This is the dressing used in our recent work~\cite{Franken:2026bff} to dress an infalling observer crossing the horizon.

The derivation of Appendix~\ref{app:4assumptions} generalizes our arguments to two-sided JT gravity with arbitrary left and right clocks $F_{\rm L}$ and $F_{\rm R}$. In a double-sided geometry, one can replace the condition that all points dressed to the right boundary lie in the right exterior by the condition that the causal relation between a dressed point and the boundaries is fixed. The derivation of the null dressing directly generalizes to regions where, from any point there are always at least two lightrays than can reach a boundary. We classify the dressing according to the causal relation between the point and the two boundaries and find the following generalized dressing.\footnote{In traversable wormhole geometries~\cite{Gao:2016bin,Maldacena:2018lmt}, there can be overlaps between these different regions such that the dressing becomes non-unique. }
    \begin{center}
    \renewcommand{\arraystretch}{1.3}
    \begin{tabular}{lll}
        Region & Labels & $p[F_L,F_R;\lambda]$\\\hline
        Left exterior & $v_L<u_L$ on $L$
        & $U=F_L(u)$, $V=F_L(v)$\\
        Right exterior & $v_R<u_R$ on $R$
        & $U=F_R(v_R)$, $V=F_R(u_R)$\\
        Future interior & $v_L$ on $L$, $v_R$ on $R$
        & $U=F_R(v_R)$, $V=F_L(v_L)$\\
        Past interior & $u_L$ on $L$, $u_R$ on $R$
        & $U=F_L(u_L)$, $V=F_R(u_R)$
    \end{tabular}
    \end{center}
In the thermofield double state~\eqref{eq:TFD}, one recovers the above dressing of~\cite{Franken:2026bff}.

\paragraph{Implication for quantum gravity near horizons.}
It is a source of much confusion whether quantum gravity effects can play a role at the horizon of a macroscopic black hole. The intuition is that all curvature invariants are small, and hence in an EFT approach one expects quantum effects to become negligible. We know that this intuition is wrong for fiducial observers outside the black hole, since they need to accelerate at Planckian energies close to the horizon, and hence are probing Planckian physics (visible e.g. for JT fiducial observer physics \cite{Mertens:2025rpa}, or in string theory corrections to the Unruh heat bath). 

The infalling observer still seems safe though since they are only using $\mathcal{O}(1)$ energies as they cross the horizon according to semi-classical intuition. 
However, at least in the JT system, this intuition is also wrong: due to the dressing to the asymptotic boundary, and the corresponding large blueshift locally near their worldline, the infalling observer accesses quantum gravity effects very close to the black hole horizon~\cite{Blommaert:2020yeo,Franken:2026bff}.\footnote{This makes the horizon operationally unreachable when taking into account finite $N$ effects~\cite{Franken:2026lgp}.} The argument of this paper shows that this is unavoidable since our null dressing is unavoidable in JT gravity. In fact, \emph{any} observer worldline would seem to have to be dressed as described in this work, and hence is sensitive to strong quantum gravity effects close to the horizon.

\section*{Acknowledgments}
We thank Panos Betzios and Olga Papadoulaki for useful discussions. TT is supported by a Research Foundation - Flanders (FWO) doctoral fellowship (11A2925N). VF, TM and BT acknowledge financial support from the European Research Council (grant BHHQG-101040024). Funded by the European Union. Views and opinions expressed are however those of the author(s) only and do not necessarily reflect those of the European Union or the European Research Council. Neither the European Union nor the granting authority can be held responsible for them.\\

\noindent \textbf{AI disclaimer.} We used Claude Opus 5.5 for cooking up the counterexamples \eqref{eq:invertible} and \eqref{eq:ratedressing2}, and for some assistance with formalizing the proof of Appendix \ref{app:4assumptions}.

\appendix 

\section{Derivation from \texorpdfstring{$\mathbf{\PSL}$}{PSL(2,R)}-covariance and analyticity}
\label{app:SL2R}
$\PSL$-covariance of the dressing functionals requires in lightcone coordinates
\begin{align}
\label{eq:orign}
M \circ U[F,\lambda] = U[M\cdot F,\lambda], \qquad
M \circ V[F,\lambda] = V[M\cdot F,\lambda],
\end{align}
where
\begin{equation}
M \cdot F \equiv \frac{aF+b}{cF+d}, \qquad M = \begin{pmatrix}a & b \\ c  & d \end{pmatrix} \in \text{PSL}(2,\mathbb{R}).
\end{equation}
This is essentially just imposing that the boundary M\"obius transformation is descending from the bulk M\"obius isometry group; if one performs a boundary M\"obius transformation of $F$, the corresponding bulk point that is constructed will be moved with the same M\"obius transformation (see Fig.~\ref{FigMobius} for an illustration). 

Equation \eqref{eq:orign} can be viewed as a functional equation for $U$ and $V$ which can be surprisingly almost uniquely solved under the assumption that $p[F]$ is analytic around $F=0$. $F=0$ is not a physical clock, but it is a limit point of sequences of physical clocks, e.g. $F(t)=\alpha t$ is physical for any $\alpha >0$, and limits to $F=0$ as $\alpha\to 0$. A more physical sequence is $F(t)=\frac{\beta}{\pi}\tanh (\frac{\pi}{\beta}t)$, which in the infinite temperature limit $\beta \to 0$ reduces to the zero-clock. Hence demanding analyticity around the infinite-temperature regime is a physical way to phrase our assumption. 
This latter condition is necessary as some $\PSL$-covariant but non-analytic dressings can evade the argument. An explicit example is given by Eq.~\eqref{eq:normal} in Appendix~\ref{app:other}. Other examples are
\begin{alignat}{2}
\label{eq:ratedressing}
U[F]&=F(u+\{F,u\}), \qquad &&V[F]=F(v), \\
\label{eq:ratedressing2}
    U[F] &= F(v) + \frac{\kappa F'(v)(F(u)-F(v))}{\kappa F'(v)+F(u)-F(v)}, \qquad &&V[F]=F(v),
\end{alignat}
which are PSL$(2,\mathbb{R})$-covariant and bijective for any value of $\kappa$, but not analytic around $F=0$.\footnote{The dressing~\eqref{eq:invertible} is a specific case of~\eqref{eq:ratedressing2} with $\kappa=u-v$.}

We first rewrite this system in homogeneous variables by introducing $U_i,V_i, F_i$, $i=1,2$ and $U=U_1/U_2$, $F=F_1/F_2$ etc. The above relations \eqref{eq:orign} then boil down to
\begin{align}
\label{eq:1}
U_1[aF_1+bF_2,cF_1+dF_2] = aU_1[F_1,F_2] + bU_2[F_1,F_2], \\
U_2[aF_1+bF_2,cF_1+dF_2] = cU_1[F_1,F_2] + dU_2[F_1,F_2],
\end{align}
and 
\begin{align}
\label{eq:2}
V_1[aF_1+bF_2,cF_1+dF_2] = aV_1[F_1,F_2] + bV_2[F_1,F_2], \\
V_2[aF_1+bF_2,cF_1+dF_2] = cV_1[F_1,F_2] + dV_2[F_1,F_2],
\end{align}
where we suppressed the labels $\lambda$ since they do not partake in this analysis. This system should have the added constraint imposed that $U_1/U_2$ is just a functional of $F=F_1/F_2$ and not of $F_1,F_2$ independently. The $U_i$ and $V_i$ functionals satisfy the same equation, so we focus our notation on the $U_i$-system, and solve it in a four-step process:
\begin{itemize}
\item Using the assumption of analyticity, we can Taylor expand $U_1$ around $F_2=0$:
\begin{equation}
U_1[\cdot ,F_2] = U_1[\cdot, 0] + \int dt \left.\frac{\delta U_1}{\delta F_2(t)}\right|_0 F_2(t) + \frac{1}{2!}\int dt dt' \left.\frac{\delta^2 U_1}{\delta F_2(t) \delta F_2(t')}\right|_0 F_2(t)F_2(t') + \hdots
\end{equation}
We take the derivative w.r.t. $d$ of \eqref{eq:1}, and then set $M = \mathbf{1}_{2\times 2}$:
\begin{align}
\int dt \frac{\delta U_1}{\delta F_2(t)}F_2(t) = 0.
\end{align}
Taylor expanding around $F_2=0$ yields
\begin{align}
\label{eq:homogeneity}
&\int dt \left.\frac{\delta U_1}{\delta F_2(t)}\right|_0 F_2(t) +\int dt dt' \left.\frac{\delta^2 U_1}{\delta F_2(t) \delta F_2(t')}\right|_0 F_2(t)F_2(t') + \hdots =0, \quad \forall F_2(t)
\end{align}
and hence $U_1[F_2]=U_1[0]$ is independent of $F_2$. We reduce the system to
\begin{align}
\label{eq:3}
U_1[aF_1+bF_2] = aU_1 + bU_2, \\
\label{eq:4}
U_2[cF_1+dF_2] = cU_1 + dU_2,
\end{align}
\item
We take the derivative w.r.t. $a$ of \eqref{eq:3}, and then set $M = \mathbf{1}_{2\times 2}$:
\begin{equation}
\label{eq:functd}
\int dt \frac{\delta U_1}{\delta F_1(t)}F_1(t) = U_1[F_1].
\end{equation}
This functional equation for $U_1$ can be solved by inserting a generic functional Taylor series of $U_1[F_1]$ around $F_1(t)=0$:
\begin{equation}
U_1[F_1] = U_1[0] + \int dt \left.\frac{\delta U_1}{\delta F_1(t)}\right|_0 F_1(t) + \frac{1}{2!}\int dt dt' \left.\frac{\delta^2 U_1}{\delta F_1(t) \delta F_1(t')}\right|_0 F_1(t)F_1(t') + \hdots
\end{equation}
Plugging this in \eqref{eq:functd} gives
\begin{align}
&\int dt \left.\frac{\delta U_1}{\delta F_1(t)}\right|_0 F_1(t) +\int dt dt' \left.\frac{\delta^2 U_1}{\delta F_1(t) \delta F_1(t')}\right|_0 F_1(t)F_1(t') + \hdots \\
&= U_1[0] + \int dt \left.\frac{\delta U_1}{\delta F_1(t)}\right|_0 F_1(t) + \frac{1}{2!}\int dt dt' \left.\frac{\delta^2 U_1}{\delta F_1(t) \delta F_1(t')}\right|_0 F_1(t)F_1(t') + \hdots
\end{align}
requiring all Taylor coefficients to vanish except at linear order. Denote $\left.\frac{\delta U_1}{\delta F_1(t)}\right|_0$ as $\alpha(t)$, and we find the general solutions
\begin{equation}
\label{eq:sol}
U_1[F_1] = \int dt \alpha(t) F_1(t), \qquad U_2[F_2] = \int dt \beta(t) F_2(t).
\end{equation}
\item
Plugging back \eqref{eq:sol} in equations \eqref{eq:3} or \eqref{eq:4} directly requires $\alpha(t)=\beta(t)$ and hence the solution is now:
\begin{equation}
\label{eq:sol2}
U_1[F_1] = \int dt \alpha(t) F_1(t), \qquad U_2[F_2] = \int dt \alpha(t) F_2(t).
\end{equation}
\item 
The projective solution $U\equiv U_1/U_2$ can be written as
\begin{equation}
U = \frac{\int dt \alpha(t) F_1(t)}{\int dt \alpha(t) F_2(t)}.
\end{equation}
The functional equation \eqref{eq:orign} however requires $U=U_1/U_2$ to be a functional of $F=F_1/F_2$ only. This is only possible now if $\alpha(t) \sim \delta (t-t_*)$. Indeed, dependence only on the ratio $F_1/F_2$, requires the functional $U$ to satisfy
the relation 
\begin{equation}
\left( \frac{\delta U_1}{\delta F_1(t)}+ \frac{F_2(t)}{F_1(t)}\frac{\delta U_1}{\delta F_2(t)} \right) = 0,
\end{equation}
or 
\begin{equation}
F_1(t)\alpha(t) = F_2(t)\alpha(t) \frac{\int dt \alpha(t) F_1(t)}{\int dt \alpha(t) F_2(t)}, \quad \forall F_1,F_2.
\end{equation}
Taking a functional derivative w.r.t. $F_1(t')$ yields
\begin{equation}
\delta(t-t')= \frac{F_2(t)}{\int dt \alpha(t) F_2(t)} \alpha(t'),
\end{equation}
or indeed $\alpha(t) \sim \delta(t-t^*)$.

We lump this $t_*$ in with the other labels $\lambda$, and hence obtain finally
\begin{equation}
U[F] = F(g(\lambda)), \qquad V[F] = F(\tilde{g}(\lambda))
\end{equation}
as the most general solution to our initial functional equation.
\end{itemize}
We finally simply denote $u \equiv g(\lambda)$ and $v \equiv \tilde{g}(\lambda)$ and obtain 
\begin{equation}
U[F] = F(u), \qquad V[F] = F(v),
\end{equation}
which is the radar dressing. Regardless on how many labels $\lambda$ were initially chosen, the final result depends just on two real numbers $u$ and $v$, interpretable as the boundary times at which light signals are sent in from the boundary.

\section{Derivation from covariance under clock relabeling and causality}
\label{app:4assumptions}

We consider the following set of assumptions on the dressing $p[F;\lambda]$:
\begin{itemize}
    \item \textbf{Clock relabeling:} We restrict ourselves to dressed operators $O(p[F;\lambda])$ for which the path-integral $O(p[F;\lambda])\xrightarrow[]{\int\mathcal{D}F e^{-S[F]}}\expval{O(\lambda)}$ is covariant under clock relabeling: a clock relabeling $F\mapsto F \circ \varphi$ is applied only through a state-independent change of labels $\lambda \mapsto \varphi\cdot \lambda$:
    \begin{equation}
        p[F\circ\text{diff};\lambda]=p[F;\text{diff}\cdot\lambda].
    \end{equation}
    \item \textbf{Causality:} Operators $O(p[F;\lambda])$ are not dressed relative to the horizon (i.e. are independent of $F(\pm\infty)$), and the causal relation between bulk points and horizons is the same for all $F$. In other words, for every $F$ and $\lambda$,
    \begin{equation}
            F(-\infty)<V[F;\lambda]<U[F;\lambda]<F(+\infty).
    \end{equation}
    We also assume that labels $\lambda$ are $2$-tuples, i.e. the labels are not redundant to determine a bulk 2d point.
        \item \textbf{PSL$(2,\mathbb{R})$-covariance:} The dressing should be covariant under $\PSL$. For every $M\in\PSL$, 
    \begin{equation}
        p[M\circ F;\lambda]=M\cdot p[F;\lambda].
    \end{equation}
\end{itemize}

We show that under the conditions above, the unique valid dressing is the radar dressing $U=F(u)$, $V=F(v)$. The argument goes in three steps. Clock relabeling shows that the dressed point only depends on $F$ at two instants $v<u$. Causality places the bulk point in the causal diamond of the boundary interval: $F(v)\leq V[F;\lambda] < U[F;\lambda] \leq F(u)$, and $\PSL$-covariance pins it to the tip of that causal diamond.

In what follows, we denote by $Q(\lambda)$ the \emph{boundary support}, i.e. the finite set of boundary points on which the dressing relies.\footnote{Formally, it is the smallest finite set of boundary times such that every $\varphi$ equal to the identity in a neighborhood of $Q(\lambda)$ satisfies $\lambda = \varphi \cdot \lambda$, i.e. it leaves the entirety of $\lambda$ invariant.} For the radar dressing, $Q=\{u,v\}$. For the normal and radial geodesic  dressings of Appendix~\ref{app:other}, $Q=\{t\}$.\footnote{Intervals are specified by their boundary endpoints.}

\begin{figure}[ht]
    \centering
    \includegraphics[width=0.35\linewidth]{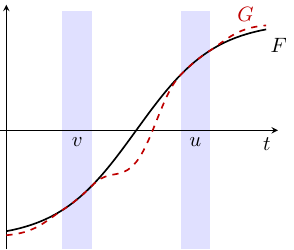}
    
    \caption{(Left panel) The point only depends on the support (in blue). So $G$ can be obtained from $F$ by a relabeling that does not alter the support. Then $F$ and $G$ dress the same bulk point.}
    \label{fig:FG}
\end{figure}

\paragraph{Points are dressed to boundary times:} 
By definition of the support, a relabeling that is trivial near $Q(\lambda)$ does not change the label. Take two Schwarzian modes $F$ and $G$ that are identical near $Q(\lambda)$, as shown in Figure~\ref{fig:FG}.
Define $
    \varphi^{-1} = F^{-1}\circ G$, which is the identity near $Q(\lambda)$. Clock relabeling and $\lambda = \varphi \cdot \lambda$ by construction of $\varphi$, ensure that
\begin{equation}
\label{eq:step1}
    p[G;\lambda] = p[F\circ \varphi^{-1};\varphi\cdot \lambda] = p[F;\lambda].
\end{equation}
Thus, clock relabeling essentially imposes some sort of locality. 

\begin{figure}[ht]
    \centering    \includegraphics[width=0.55\linewidth]{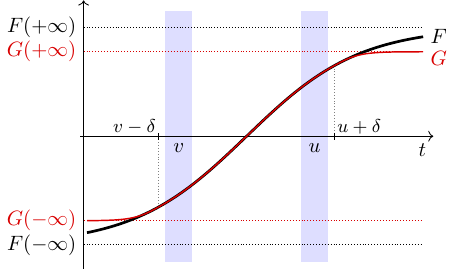}  \hspace{1.3cm}\includegraphics[width=0.3\linewidth]{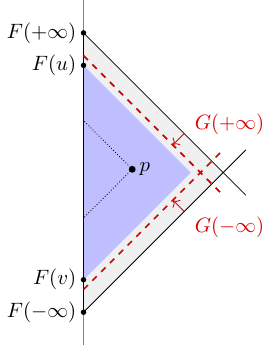} 
    \caption{(Left panel) We can stop the clock $G(t)$ just after $u$ and start it just before $v$. (Right panel) This procedure does not move the dressed point $p$ but brings the horizons (black lines) to the boundary (dashed red lines) of the causal diamond (in blue) of $[F(v),F(u)]$. The bulk point $p$ remains inside the horizon for every $F$ so it must lie in the blue region. For the blue diamond to be non-trivial without being redundant, the support must consist of two points $v$ and $u$. 
    }
    \label{fig:caus}
\end{figure}

\paragraph{The point lies in the causal diamond of the support:} 
Write $v=\min Q(\lambda)$ and $u=\max Q(\lambda)$. Since the dressing only depends on $F$ around $Q(\lambda)$, we can take $G$ to be equal to $F$ in $[v-\delta,u+\delta]$, and slowly saturate to $~F(v-\delta)-\delta$ and $~F(u+\delta)+\delta$ away from this interval. See Figure~\ref{fig:caus} (left). The endpoint of that clock $V=G(-\infty)$ and $U=G(+\infty)$ becomes $F(v)$ and $F(u)$ in the limit $\delta\rightarrow 0$, and causality imposes 
\begin{equation}
\label{eq:caus}
    F(v)\leq V[F;\lambda] < U[F;\lambda] \leq F(u).
\end{equation}
In other words, the fact that the dressing only depends on $F$ around the supports implies that we can always find other clocks for which the endpoints approach the support of the dressing. Causality enforces that the point remains in inside the horizon, so it must lie in the causal diamond of the support. This is shown in Figure~\ref{fig:caus} (right).
Hence the bulk point lies in the causal diamond of $[F(v),F(u)]$. This is labeled by \emph{precisely two} distinct boundary points $v$ and $u$, if we are to reconstruct a point not on the boundary.

\paragraph{The dressing is ultralocal in $F(v)$ and $F(u)$:} 
The dressing functionals $U[F;\lambda]$ and $V[F;\lambda]$ cannot depend on derivatives of $F$, since these transform non-trivially under relabeling (e.g. $F'\mapsto F'/\varphi'$), and the previous step ensured that this non-trivial transformation cannot be re-absorbed into the transformation law of an additional label (one can in principle do this for geodesic dressings for example). Thus the dressing is ultralocal:
\begin{equation}
    U[F;\lambda] = U(F(u),F(v)),\qquad V[F;\lambda] = V(F(u),F(v)).
\end{equation}

\begin{figure}[ht]
    \centering
    \includegraphics[width=0.35\linewidth]{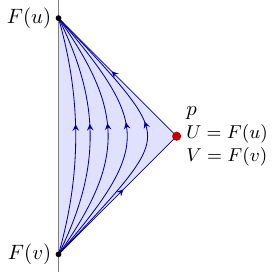}
    \caption{We consider the $\PSL$ boost that fixes the endpoints $F(u)$ and $F(v)$. By the previous arguments, it also fixes the bulk point. The Poincar\'e coordinates $U$ and $V$ being invariant under this boost uniquely selects the radar dressing.}
    \label{fig:PSL}
\end{figure}

\paragraph{$\PSL$-covariance picks the tip of the diamond:} 
Finally, consider the specific Möbius transform $M$ that fixes $F(v)$ and $F(u)$, shown in Figure~\ref{fig:PSL}.
Then, $\PSL$-covariance imposes that the boost takes the dressed point to itself, $M\cdot U=U$ and $M\cdot V=V$. Since the \emph{only} fixed points are $F(u)$ and $F(v)$, this means $V,U\in\left\{F(u),F(v)\right\}$. The condition $U>V$ selects the unique solution:
\begin{equation}
    U[F;\lambda] = F(u),\qquad V[F;\lambda] = F(v),
\end{equation}
which concludes the proof. 

\section{Geodesic dressings}
\label{app:other}
The renormalized length $L(t)$ along a spacelike geodesic between a given bulk point $(U,V)$ and another point on the wiggly boundary curve at $t$  is
\begin{equation}
    e^{L(t)}  =\frac{2\left(U-F(t)\right)\left(F(t)-V\right)}{(U-V)\,F'(t)}.
\end{equation}

One alternative choice of geodesic dressing is to consider the \textbf{radial geodesic} perpendicular to the asymptotic boundary~\cite{Blommaert2019,Nitti:2024iyj}. Fix a boundary time $t$, and follow the radial direction for a renormalized proper distance $d=e^{L(t)}$:
    \begin{equation}
    \label{eq:radial}
       U[F;t,d]=F(t)+F'(t)d,\quad V[F;t,d]=F(t)-F'(t)d.
    \end{equation}
This is illustrated in Fig.~\ref{FigNormal} (left). This dressing is not $\PSL$-covariant, since specifying the normal direction w.r.t. the \emph{asymptotic} boundary does not specify a geodesic uniquely; a fixed-Poincar\'e-time geodesic $F=\text{constant}$ does not map by M\"obius transformations into a fixed-Poincar\'e-time geodesic.
    
Another approach is to select the \textbf{geodesic normal to the wiggly boundary curve}, as illustrated in Fig.~\ref{FigNormal} (right).\footnote{More general choices were discussed in \cite{Harlow:2021dfp} where one specifies the geodesic by its boost angle w.r.t. the wiggly boundary curve.} The geodesic is orthogonal to the boundary if $e^{L(t)}$ is stationary at $t$,  $\partial_s e^{L(s)}\vert_{s=t}=0$. This and the condition $e^{L(t)}=\zeta$ are applied to $U=F(t)+a$ and $V=F(t)+b$. The conditions imply
\begin{align}
    a+b= -ab\frac{F''}{F'^2}, \qquad
    a-b= -ab\frac{2}{F'\zeta}.
\end{align}
This is solved by $a=2\zeta F'^2/(2F'-\zeta F'')$ and $b=-2\zeta F'^2/(2F'+\zeta F'')$, and hence we obtain the dressing functionals:
\begin{equation}
\label{eq:normal}
\boxed{
        U=F(t)+\frac{2\zeta F'(t)^2}{2F'(t)-\zeta F''(t)},\quad V=F(t)-\frac{2\zeta F'(t)^2}{2F'(t)+\zeta F''(t)}}.
\end{equation}
As a sanity check, the trajectory \eqref{eq:normal} parametrizes the hyperbola $(T-c)^2-Z^2=R^2$, with
    \begin{align}
c = \frac{F(t)F''(t)-F'^2}{F''}, \qquad R^2=\frac{F'^4}{F''^2}.
    \end{align}
The tangent vector around $\zeta=0$ is
    \begin{equation}
dU/d\zeta \approx F'+2\zeta F'' + \mathcal{O}(\zeta^2), \qquad dV/d\zeta \approx -F' + \mathcal{O}(\zeta^2),
    \end{equation}
    such that
    \begin{equation}
dT/d\zeta \approx \zeta F'' + \mathcal{O}(\zeta^2), \qquad dZ/d\zeta \approx F' + \mathcal{O}(\zeta).
    \end{equation}
    Setting $\zeta = \epsilon$,
    this is indeed perpendicular to the boundary tangent vector $\sim (F',\epsilon F'')$.
    Finally, one has $-g_{\mu\nu}\frac{dU}{d\zeta}\frac{dV}{d\zeta} =  \frac{1}{\zeta^2}$, and hence indeed the proper length is $\log \zeta$.

The dressing~\eqref{eq:normal} is PSL$(2,\mathbb{R})$-covariant, as can be explicitly checked. However, it is not invertible: different labels may define the same bulk points. Indeed, the determinant of the Jacobian $\partial(U,V)/\partial(t,\zeta)$ vanishes at labels $(t_*,\zeta_*)$ related by
\begin{equation}
    \zeta_*=\frac{2 F'(t_*)}{\sqrt{3 F''(t_*)^2-2 F^{'''}(t_*) F'(t_*)}} = \sqrt{-\frac{2}{\left\{F,t_*\right\}}}.
\end{equation}
This is very explicit for the thermal state $F(t)=\frac{\beta}{\pi}\tanh\left(\frac{\pi}{\beta}t\right)$, where for $\zeta=\beta/\pi$ fixed, all boundary times lead to the same point $(U=\beta/\pi,V=-\beta/\pi)$, which is the bifurcate horizon. More generally, if one considers an off-shell clock $F$ for which the Schwarzian derivative can become arbitrarily large at some time $t_*$,\footnote{A large Schwarzian derivative, means a large energy profile $H_{\rm R}(t)\equiv -C\{F,t\}$. Thus large energy fluctuations can cause the bulk dressing to break down much closer to the boundary than expected, as intuitively expected in a theory of gravitational fluctuations where such energy fluctuations correspond to strongly gravitational objects in the bulk that cause lensing of geodesics.} then one can make the corresponding breakdown location $\zeta_*$ as small as possible. Hence in this sense this dressing within the quantum path integral is expected to break down ``almost everywhere''.

Let us illustrate why the dressing \eqref{eq:normal} is not appropriate for the general path integral directly from our assumptions of Section \ref{sec:dressing}. The reason is that it violates background independence $\text{diff}\circ p[F]=p[\text{diff}\vert_{\partial\mathcal{M}}\circ F]$, essentially due to the fact that one needs to define the normal direction with respect to the boundary. This is a background dependent definition and breaks the assumption that the dressing is a boundary-intrinsic recipe. To show this explicitly in some example, take the normal dressing with the thermal boundary curve $F=\frac{\beta}{\pi}\tanh\left(\frac{\pi}{\beta} f(t)\right)$. A bulk diffeomorphism acts as $\text{diff}\circ p[F]$, and therefore amounts to dress points to the clock $F$ according to:\footnote{This statement relies on the vanishing UV cutoff limit. Indeed, the boundary curve is defined as $U= F(t)+\epsilon F'(t),V=F(t)-\epsilon F'(t)$. Now, $\text{diff}\cdot (U,V)\vert_{\partial\mathcal{M}} = (\text{diff}\vert_{\partial\mathcal{M}}\circ (F+\epsilon F'),\text{diff}\vert_{\partial\mathcal{M}}\circ (F-\epsilon F'))$ is equal to $( \text{diff}\vert_{\partial\mathcal{M}}\circ F+\epsilon (\text{diff}\vert_{\partial\mathcal{M}}\circ F)', \text{diff}\vert_{\partial\mathcal{M}}\circ F-\epsilon (\text{diff}\vert_{\partial\mathcal{M}}\circ F)')$ only in the $\epsilon\rightarrow 0$ limit.} 
\begin{align}
\begin{split}
\label{eq:normaltothermal}
     \tilde{u}(U[F])=\frac{\beta}{\pi}\tanh^{-1}\left(\frac{\pi}{\beta} U[F]\right)&= f(t) + \frac{\beta}{\pi}\tanh^{-1}\left(\frac{\pi}{\beta}\frac{2\zeta f'(t)^2}{2f'(t)-\zeta f''(t)}\right),\\
    \tilde{v}(V[F])=\frac{\beta}{\pi}\tanh^{-1}\left(\frac{\pi}{\beta} V[F]\right)&= f(t) - \frac{\beta}{\pi}\tanh^{-1}\left(\frac{\pi}{\beta}\frac{2\zeta f'(t)^2}{2f'(t)+\zeta f''(t)}\right).
\end{split}
\end{align}
On the other hand, acting only on the boundary curve as $p[\text{diff}\vert_{\partial\mathcal{M}}\circ F]$ amounts to 
\begin{align}
\label{eq:normalthermal}
        \tilde{u}[f]=f(t)+\frac{2\zeta f'(t)^2}{2f'(t)-\zeta f''(t)},\qquad
        \tilde{v}[f]=f(t)-\frac{2\zeta f'(t)^2}{2f'(t)+\zeta f''(t)}.
\end{align}
In both scenarios, the boundary curve is $f(t)$ and the only difference is the frame that is used (the original Poincaré metric or the black hole metric). The inequivalence between the two prescriptions is a violation of background independence, which illustrates the fact that normal dressing is not a boundary-intrinsic definition and depends on the background. 

\bibliographystyle{JHEP} 
\bibliography{references.bib}

@article{Mertens:2025rpa,
    author = "Mertens, Thomas G. and Tappeiner, Thomas and de S. L. Torres, Bruno",
    title = "{Fiducial observers and the thermal atmosphere in the black hole quantum throat}",
    eprint = "2507.20983",
    archivePrefix = "arXiv",
    primaryClass = "hep-th",
    doi = "10.1007/JHEP04(2026)145",
    journal = "JHEP",
    volume = "04",
    pages = "145",
    year = "2026"
}

@article{Saad:2019lba,
    author = "Saad, Phil and Shenker, Stephen H. and Stanford, Douglas",
    title = "{JT gravity as a matrix integral}",
    eprint = "1903.11115",
    archivePrefix = "arXiv",
    primaryClass = "hep-th",
    month = "3",
    year = "2019"
}

@article{Marolf:2015jha,
    author = "Marolf, Donald",
    title = "{Comments on Microcausality, Chaos, and Gravitational Observables}",
    eprint = "1508.00939",
    archivePrefix = "arXiv",
    primaryClass = "gr-qc",
    doi = "10.1088/0264-9381/32/24/245003",
    journal = "Class. Quant. Grav.",
    volume = "32",
    number = "24",
    pages = "245003",
    year = "2015"
}

@article{Kabat:2011rz,
    author = "Kabat, Daniel and Lifschytz, Gilad and Lowe, David A.",
    title = "{Constructing local bulk observables in interacting AdS/CFT}",
    eprint = "1102.2910",
    archivePrefix = "arXiv",
    primaryClass = "hep-th",
    doi = "10.1103/PhysRevD.83.106009",
    journal = "Phys. Rev. D",
    volume = "83",
    pages = "106009",
    year = "2011"
}

@article{Lowe:2008ra,
    author = "Lowe, David A. and Roy, Shubho",
    title = "{Holographic description of asymptotically AdS(2) collapse geometries}",
    eprint = "0810.1750",
    archivePrefix = "arXiv",
    primaryClass = "hep-th",
    reportNumber = "BROWN-HET-1566",
    doi = "10.1103/PhysRevD.78.124017",
    journal = "Phys. Rev. D",
    volume = "78",
    pages = "124017",
    year = "2008"
}

@article{Banks:1998dd,
    author = "Banks, Tom and Douglas, Michael R. and Horowitz, Gary T. and Martinec, Emil J.",
    title = "{AdS dynamics from conformal field theory}",
    eprint = "hep-th/9808016",
    archivePrefix = "arXiv",
    reportNumber = "NSF-ITP-98-082, EFI-98-30",
    month = "8",
    year = "1998"
}

@article{Harlow:2018tng,
    author = "Harlow, Daniel and Ooguri, Hirosi",
    title = "{Symmetries in quantum field theory and quantum gravity}",
    eprint = "1810.05338",
    archivePrefix = "arXiv",
    primaryClass = "hep-th",
    doi = "10.1007/s00220-021-04040-y",
    journal = "Commun. Math. Phys.",
    volume = "383",
    number = "3",
    pages = "1669--1804",
    year = "2021"
}

@article{Yang:2018gdb,
    author = "Yang, Zhenbin",
    title = "{The Quantum Gravity Dynamics of Near Extremal Black Holes}",
    eprint = "1809.08647",
    archivePrefix = "arXiv",
    primaryClass = "hep-th",
    doi = "10.1007/JHEP05(2019)205",
    journal = "JHEP",
    volume = "05",
    pages = "205",
    year = "2019"
}

@article{Iliesiu:2021ari,
    author = "Iliesiu, Luca V. and Mezei, M{\'a}rk and S{\'a}rosi, G{\'a}bor",
    title = "{The volume of the black hole interior at late times}",
    eprint = "2107.06286",
    archivePrefix = "arXiv",
    primaryClass = "hep-th",
    reportNumber = "CERN-TH-2021-102",
    doi = "10.1007/JHEP07(2022)073",
    journal = "JHEP",
    volume = "07",
    pages = "073",
    year = "2022"
}

@incollection{DeWitt:1962,
  author    = {DeWitt, Bryce S.},
  title     = {The Quantization of Geometry},
  booktitle = {Gravitation: An Introduction to Current Research},
  editor    = {Witten, Louis},
  publisher = {John Wiley \& Sons},
  address   = {New York},
  year      = {1962},
  chapter   = {8},
  pages     = {266--381}
}

@article{Nitti:2024iyj,
    author = "Nitti, Francesco and Piazza, Federico and Taskov, Alexander",
    title = "{Relativity of the event: examples in JT gravity and linearized GR}",
    eprint = "2402.01847",
    archivePrefix = "arXiv",
    primaryClass = "hep-th",
    doi = "10.1007/JHEP10(2024)092",
    journal = "JHEP",
    volume = "10",
    pages = "092",
    year = "2024"
}

@article{Liu:2024qnh,
    author = "Liu, Xiao-Long and Yue, Cong-Yuan and Nian, Jun and Zheng, Wenni",
    title = "{Quantum-Corrected Holographic Wilson Loop Expectation Values and Super-Yang-Mills Confinement}",
    eprint = "2412.11107",
    archivePrefix = "arXiv",
    primaryClass = "hep-th",
    month = "12",
    year = "2024"
}

@article{Tierz:2026iww,
    author = "Tierz, Miguel",
    title = "{Exact Schwarzian Metric Factor and Holographic Wilson-Loop Screening}",
    eprint = "2607.03120",
    archivePrefix = "arXiv",
    primaryClass = "hep-th",
    month = "7",
    year = "2026"
}

@article{Blommaert2019,
  author = {Blommaert, Andreas and Mertens, Thomas G. and Verschelde, Henri},
  title = {{Clocks and Rods in Jackiw-Teitelboim Quantum Gravity}},
  eprint = {1902.11194},
  archiveprefix = {arXiv},
  primaryclass = {hep-th},
  doi = {10.1007/JHEP09(2019)060},
  journal = {JHEP},
  volume = {09},
  pages = {060},
  year = {2019},
}

@article{Franken:2026bff,
  author = {Franken, Victor and Mertens, Thomas G. and de S. L. Torres, Bruno},
  title = {{Falling through the horizon of a quantum black hole}},
  eprint = {2607.03344},
  archiveprefix = {arXiv},
  primaryclass = {hep-th},
  month = {7},
  year = {2026},
}

@article{Mertens:2019bvy,
    author = "Mertens, Thomas G.",
    title = "{Towards Black Hole Evaporation in Jackiw-Teitelboim Gravity}",
    eprint = "1903.10485",
    archivePrefix = "arXiv",
    primaryClass = "hep-th",
    doi = "10.1007/JHEP07(2019)097",
    journal = "JHEP",
    volume = "07",
    pages = "097",
    year = "2019"
}

@article{Blommaert:2020yeo,
    author = "Blommaert, Andreas and Mertens, Thomas G. and Verschelde, Henri",
    title = "{Unruh detectors and quantum chaos in JT gravity}",
    eprint = "2005.13058",
    archivePrefix = "arXiv",
    primaryClass = "hep-th",
    doi = "10.1007/JHEP03(2021)086",
    journal = "JHEP",
    volume = "03",
    pages = "086",
    year = "2021"
}

@article{Franken:2026lgp,
    author = "Franken, Victor and Mertens, Thomas G. and de S. L. Torres, Bruno",
    title = "{The endless journey towards the horizon of a quantum black hole}",
    eprint = "2609.05164",
    archivePrefix = "arXiv",
    primaryClass = "hep-th",
    month = "9",
    year = "2026"
}

@article{DeVuyst:2022bua,
    author = "De Vuyst, Julian and Mertens, Thomas G.",
    title = "{Operational islands and black hole dissipation in JT gravity}",
    eprint = "2207.03351",
    archivePrefix = "arXiv",
    primaryClass = "hep-th",
    doi = "10.1007/JHEP01(2023)027",
    journal = "JHEP",
    volume = "01",
    pages = "027",
    year = "2023"
}

@article{Maldacena:2019cbz,
    author = "Maldacena, Juan and Turiaci, Gustavo J. and Yang, Zhenbin",
    title = "{Two dimensional Nearly de Sitter gravity}",
    eprint = "1904.01911",
    archivePrefix = "arXiv",
    primaryClass = "hep-th",
    doi = "10.1007/JHEP01(2021)139",
    journal = "JHEP",
    volume = "01",
    pages = "139",
    year = "2021"
}

@article{Blommaert:2020tht,
    author = "Blommaert, Andreas",
    title = "{Searching for butterflies in dS JT gravity}",
    eprint = "2010.14539",
    archivePrefix = "arXiv",
    primaryClass = "hep-th",
    doi = "10.1007/JHEP11(2023)122",
    journal = "JHEP",
    volume = "11",
    pages = "122",
    year = "2023"
}

@article{Maldacena:2018lmt,
    author = "Maldacena, Juan and Qi, Xiao-Liang",
    title = "{Eternal traversable wormhole}",
    eprint = "1804.00491",
    archivePrefix = "arXiv",
    primaryClass = "hep-th",
    month = "4",
    year = "2018"
}

@article{Gao:2016bin,
    author = "Gao, Ping and Jafferis, Daniel Louis and Wall, Aron C.",
    title = "{Traversable Wormholes via a Double Trace Deformation}",
    eprint = "1608.05687",
    archivePrefix = "arXiv",
    primaryClass = "hep-th",
    doi = "10.1007/JHEP12(2017)151",
    journal = "JHEP",
    volume = "12",
    pages = "151",
    year = "2017"
}

@article{Goeller:2022rsx,
    author = "Goeller, Christophe and Hoehn, Philipp A. and Kirklin, Josh",
    title = "{Diffeomorphism-invariant observables and dynamical frames in gravity: reconciling bulk locality with general covariance}",
    eprint = "2206.01193",
    archivePrefix = "arXiv",
    primaryClass = "hep-th",
    month = "6",
    year = "2022"
}

@article{Hamilton:2005ju,
    author = "Hamilton, Alex and Kabat, Daniel N. and Lifschytz, Gilad and Lowe, David A.",
    title = "{Local bulk operators in AdS/CFT: A Boundary view of horizons and locality}",
    eprint = "hep-th/0506118",
    archivePrefix = "arXiv",
    reportNumber = "BROWN-HET-1448, CU-TP-1130",
    doi = "10.1103/PhysRevD.73.086003",
    journal = "Phys. Rev. D",
    volume = "73",
    pages = "086003",
    year = "2006"
}

@article{Hamilton:2006az,
    author = "Hamilton, Alex and Kabat, Daniel N. and Lifschytz, Gilad and Lowe, David A.",
    title = "{Holographic representation of local bulk operators}",
    eprint = "hep-th/0606141",
    archivePrefix = "arXiv",
    reportNumber = "CU-TP-1149",
    doi = "10.1103/PhysRevD.74.066009",
    journal = "Phys. Rev. D",
    volume = "74",
    pages = "066009",
    year = "2006"
}

@article{Lewkowycz:2016ukf,
    author = "Lewkowycz, Aitor and Turiaci, Gustavo J. and Verlinde, Herman",
    title = "{A CFT Perspective on Gravitational Dressing and Bulk Locality}",
    eprint = "1608.08977",
    archivePrefix = "arXiv",
    primaryClass = "hep-th",
    doi = "10.1007/JHEP01(2017)004",
    journal = "JHEP",
    volume = "01",
    pages = "004",
    year = "2017"
}

@article{Almheiri:2017fbd,
    author = "Almheiri, Ahmed and Anous, Tarek and Lewkowycz, Aitor",
    title = "{Inside out: meet the operators inside the horizon. On bulk reconstruction behind causal horizons}",
    eprint = "1707.06622",
    archivePrefix = "arXiv",
    primaryClass = "hep-th",
    doi = "10.1007/JHEP01(2018)028",
    journal = "JHEP",
    volume = "01",
    pages = "028",
    year = "2018"
}

@article{Anand:2017dav,
    author = "Anand, Nikhil and Chen, Hongbin and Fitzpatrick, A. Liam and Kaplan, Jared and Li, Daliang",
    title = "{An Exact Operator That Knows Its Location}",
    eprint = "1708.04246",
    archivePrefix = "arXiv",
    primaryClass = "hep-th",
    doi = "10.1007/JHEP02(2018)012",
    journal = "JHEP",
    volume = "02",
    pages = "012",
    year = "2018"
}

@article{Giddings:2005id,
    author = "Giddings, Steven B. and Marolf, Donald and Hartle, James B.",
    title = "{Observables in effective gravity}",
    eprint = "hep-th/0512200",
    archivePrefix = "arXiv",
    doi = "10.1103/PhysRevD.74.064018",
    journal = "Phys. Rev. D",
    volume = "74",
    pages = "064018",
    year = "2006"
}

@article{Donnelly:2015hta,
    author = "Donnelly, William and Giddings, Steven B.",
    title = "{Diffeomorphism-invariant observables and their nonlocal algebra}",
    eprint = "1507.07921",
    archivePrefix = "arXiv",
    primaryClass = "hep-th",
    reportNumber = "NSF-KITP-15-133",
    doi = "10.1103/PhysRevD.93.024030",
    journal = "Phys. Rev. D",
    volume = "93",
    number = "2",
    pages = "024030",
    year = "2016",
    note = "[Erratum: Phys.Rev.D 94, 029903 (2016)]"
}

@article{Donnelly:2016rvo,
    author = "Donnelly, William and Giddings, Steven B.",
    title = "{Observables, gravitational dressing, and obstructions to locality and subsystems}",
    eprint = "1607.01025",
    archivePrefix = "arXiv",
    primaryClass = "hep-th",
    doi = "10.1103/PhysRevD.94.104038",
    journal = "Phys. Rev. D",
    volume = "94",
    number = "10",
    pages = "104038",
    year = "2016"
}

@article{Hoehn:2020epv,
    author = "Hoehn, Philipp A. and Smith, Alexander R. H. and Lock, Maximilian P. E.",
    title = "{Equivalence of Approaches to Relational Quantum Dynamics in Relativistic Settings}",
    eprint = "2007.00580",
    archivePrefix = "arXiv",
    primaryClass = "gr-qc",
    doi = "10.3389/fphy.2021.587083",
    journal = "Front. in Phys.",
    volume = "9",
    pages = "181",
    year = "2021"
}

@article{Giddings:2025xym,
    author = "Giddings, Steven B.",
    title = "{Quantum gravity observables: observation, algebras, and mathematical structure$^{*}$}",
    eprint = "2505.22708",
    archivePrefix = "arXiv",
    primaryClass = "hep-th",
    doi = "10.1088/1751-8121/ae0b12",
    journal = "J. Phys. A",
    volume = "58",
    number = "41",
    pages = "415401",
    year = "2025"
}

@article{Dittrich:2006ee,
    author = "Dittrich, Bianca and Tambornino, Johannes",
    title = "{A Perturbative approach to Dirac observables and their space-time algebra}",
    eprint = "gr-qc/0610060",
    archivePrefix = "arXiv",
    doi = "10.1088/0264-9381/24/4/001",
    journal = "Class. Quant. Grav.",
    volume = "24",
    pages = "757--784",
    year = "2007"
}

@article{Susskind:1998dq,
    author = "Susskind, Leonard and Witten, Edward",
    title = "{The Holographic bound in anti-de Sitter space}",
    eprint = "hep-th/9805114",
    archivePrefix = "arXiv",
    reportNumber = "SU-ITP-98-39, IASSNS-HEP-98-44",
    month = "5",
    year = "1998"
}

@article{Mertens:2022irh,
    author = "Mertens, Thomas G. and Turiaci, Gustavo J.",
    title = "{Solvable models of quantum black holes: a review on Jackiw{\textendash}Teitelboim gravity}",
    eprint = "2210.10846",
    archivePrefix = "arXiv",
    primaryClass = "hep-th",
    doi = "10.1007/s41114-023-00046-1",
    journal = "Living Rev. Rel.",
    volume = "26",
    number = "1",
    pages = "4",
    year = "2023"
}

@article{Jensen:2016pah,
    author = "Jensen, Kristan",
    title = "{Chaos in AdS$_2$ Holography}",
    eprint = "1605.06098",
    archivePrefix = "arXiv",
    primaryClass = "hep-th",
    doi = "10.1103/PhysRevLett.117.111601",
    journal = "Phys. Rev. Lett.",
    volume = "117",
    number = "11",
    pages = "111601",
    year = "2016"
}

@article{Maldacena:2016upp,
    author = "Maldacena, Juan and Stanford, Douglas and Yang, Zhenbin",
    title = "{Conformal symmetry and its breaking in two dimensional Nearly Anti-de-Sitter space}",
    eprint = "1606.01857",
    archivePrefix = "arXiv",
    primaryClass = "hep-th",
    doi = "10.1093/ptep/ptw124",
    journal = "PTEP",
    volume = "2016",
    number = "12",
    pages = "12C104",
    year = "2016"
}

@article{Engelsoy:2016xyb,
    author = {Engels{\"o}y, Julius and Mertens, Thomas G. and Verlinde, Herman},
    title = "{An investigation of AdS$_{2}$ backreaction and holography}",
    eprint = "1606.03438",
    archivePrefix = "arXiv",
    primaryClass = "hep-th",
    doi = "10.1007/JHEP07(2016)139",
    journal = "JHEP",
    volume = "07",
    pages = "139",
    year = "2016"
}

@article{Jackiw:1984je,
      author         = "Jackiw, R.",
      title          = "{Lower Dimensional Gravity}",
      booktitle      = "{1984 Meeting of the Division of Particles and Fields of
                        the APS Santa Fe, New Mexico, October 31-November 3,
                        1984}",
      journal        = "Nucl. Phys.",
      volume         = "B252",
      year           = "1985",
      pages          = "343-356",
      doi            = "10.1016/0550-3213(85)90448-1",
      reportNumber   = "MIT-CTP-1203",
      SLACcitation   = "%%CITATION = NUPHA,B252,343;%%"
}

@article{Teitelboim:1983ux,
      author         = "Teitelboim, C.",
      title          = "{Gravitation and Hamiltonian Structure in Two Space-Time
                        Dimensions}",
      journal        = "Phys. Lett.",
      volume         = "126B",
      year           = "1983",
      pages          = "41-45",
      doi            = "10.1016/0370-2693(83)90012-6",
      SLACcitation   = "%%CITATION = PHLTA,126B,41;%%"
}

@article{Almheiri:2014cka,
    author = "Almheiri, Ahmed and Polchinski, Joseph",
    title = "{Models of AdS$_{2}$ backreaction and holography}",
    eprint = "1402.6334",
    archivePrefix = "arXiv",
    primaryClass = "hep-th",
    doi = "10.1007/JHEP11(2015)014",
    journal = "JHEP",
    volume = "11",
    pages = "014",
    year = "2015"
}

@article{Chandrasekaran:2022cip,
    author = "Chandrasekaran, Venkatesa and Longo, Roberto and Penington, Geoff and Witten, Edward",
    title = "{An algebra of observables for de Sitter space}",
    eprint = "2206.10780",
    archivePrefix = "arXiv",
    primaryClass = "hep-th",
    doi = "10.1007/JHEP02(2023)082",
    journal = "JHEP",
    volume = "02",
    pages = "082",
    year = "2023"
}

@article{Witten:2021unn,
    author = "Witten, Edward",
    title = "{Gravity and the crossed product}",
    eprint = "2112.12828",
    archivePrefix = "arXiv",
    primaryClass = "hep-th",
    doi = "10.1007/JHEP10(2022)008",
    journal = "JHEP",
    volume = "10",
    pages = "008",
    year = "2022"
}

@article{Jensen:2023yxy,
    author = "Jensen, Kristan and Sorce, Jonathan and Speranza, Antony J.",
    title = "{Generalized entropy for general subregions in quantum gravity}",
    eprint = "2306.01837",
    archivePrefix = "arXiv",
    primaryClass = "hep-th",
    doi = "10.1007/JHEP12(2023)020",
    journal = "JHEP",
    volume = "12",
    pages = "020",
    year = "2023"
}

@article{Sorce:2024zme,
    author = "Sorce, Jonathan",
    title = "{Analyticity and the Unruh effect: a study of local modular flow}",
    eprint = "2403.18937",
    archivePrefix = "arXiv",
    primaryClass = "hep-th",
    reportNumber = "MIT-CTP/5699",
    doi = "10.1007/JHEP09(2024)040",
    journal = "JHEP",
    volume = "24",
    pages = "040",
    year = "2024"
}

@article{Harlow:2021dfp,
    author = "Harlow, Daniel and Wu, Jie-qiang",
    title = "{Algebra of diffeomorphism-invariant observables in Jackiw-Teitelboim gravity}",
    eprint = "2108.04841",
    archivePrefix = "arXiv",
    primaryClass = "hep-th",
    doi = "10.1007/JHEP05(2022)097",
    journal = "JHEP",
    volume = "05",
    pages = "097",
    year = "2022"
}

@article{Heemskerk:2012mn,
    author = "Heemskerk, Idse and Marolf, Donald and Polchinski, Joseph and Sully, James",
    title = "{Bulk and Transhorizon Measurements in AdS/CFT}",
    eprint = "1201.3664",
    archivePrefix = "arXiv",
    primaryClass = "hep-th",
    reportNumber = "NSF-KITP-12-081",
    doi = "10.1007/JHEP10(2012)165",
    journal = "JHEP",
    volume = "10",
    pages = "165",
    year = "2012"
}

@article{Kolchmeyer:2023gwa,
    author = "Kolchmeyer, David K.",
    title = "{von Neumann algebras in JT gravity}",
    eprint = "2303.04701",
    archivePrefix = "arXiv",
    primaryClass = "hep-th",
    doi = "10.1007/JHEP06(2023)067",
    journal = "JHEP",
    volume = "06",
    pages = "067",
    year = "2023"
}

@article{Penington:2023dql,
    author = "Penington, Geoff and Witten, Edward",
    title = "{Algebras and States in JT Gravity}",
    eprint = "2301.07257",
    archivePrefix = "arXiv",
    primaryClass = "hep-th",
    month = "1",
    year = "2023"
}

@article{Boruch:2024kvv,
    author = "Boruch, Jan and Iliesiu, Luca V. and Lin, Guanda and Yan, Cynthia",
    title = "{How the Hilbert space of two-sided black holes factorises}",
    eprint = "2406.04396",
    archivePrefix = "arXiv",
    primaryClass = "hep-th",
    doi = "10.1007/JHEP06(2025)092",
    journal = "JHEP",
    volume = "06",
    pages = "092",
    year = "2025"
}

@article{Leutheusser:2021frk,
  author = {Leutheusser, Samuel Aaron Wehlau and Liu, Hong},
  title = {{Emergent Times in Holographic Duality}},
  eprint = {2112.12156},
  archiveprefix = {arXiv},
  primaryclass = {hep-th},
  reportnumber = {MIT-CTP/5382},
  doi = {10.1103/PhysRevD.108.086020},
  journal = {Phys. Rev. D},
  volume = {108},
  number = {8},
  pages = {086020},
  year = {2023},
}

@article{Leutheusser:2022bgi,
  author = {Leutheusser, Sam and Liu, Hong},
  title = {{Subregion-subalgebra duality: Emergence of space and time in holography}},
  eprint = {2212.13266},
  archiveprefix = {arXiv},
  primaryclass = {hep-th},
  doi = {10.1103/PhysRevD.111.066021},
  journal = {Phys. Rev. D},
  volume = {111},
  number = {6},
  pages = {066021},
  year = {2025},
}

@article{Xiao:2014uea,
    author = "Xiao, Xiao",
    title = "{Holographic representation of local operators in de sitter space}",
    eprint = "1402.7080",
    archivePrefix = "arXiv",
    primaryClass = "hep-th",
    doi = "10.1103/PhysRevD.90.024061",
    journal = "Phys. Rev. D",
    volume = "90",
    number = "2",
    pages = "024061",
    year = "2014"
}

@article{Parikh:2002py,
    author = "Parikh, Maulik K. and Savonije, Ivo and Verlinde, Erik P.",
    title = "{Elliptic de Sitter space: dS/Z(2)}",
    eprint = "hep-th/0209120",
    archivePrefix = "arXiv",
    reportNumber = "CU-TP-1065, SPIN-2002-24, PUPT-2045",
    doi = "10.1103/PhysRevD.67.064005",
    journal = "Phys. Rev. D",
    volume = "67",
    pages = "064005",
    year = "2003"
}

@article{Goldar:2024crc,
    author = "Goldar, Arundhati and Kajuri, Nirmalya",
    title = "{Bulk reconstruction in de Sitter spacetime}",
    eprint = "2405.16832",
    archivePrefix = "arXiv",
    primaryClass = "hep-th",
    reportNumber = "139655",
    doi = "10.1016/j.physletb.2025.139655",
    journal = "Phys. Lett. B",
    volume = "868",
    pages = "139655",
    year = "2025"
}

@article{Engelhardt:2016wgb,
    author = "Engelhardt, Netta and Horowitz, Gary T.",
    title = "{Towards a Reconstruction of General Bulk Metrics}",
    eprint = "1605.01070",
    archivePrefix = "arXiv",
    primaryClass = "hep-th",
    doi = "10.1088/1361-6382/34/1/015004",
    journal = "Class. Quant. Grav.",
    volume = "34",
    number = "1",
    pages = "015004",
    year = "2017"
}

@article{Engelhardt:2016vdk,
    author = "Engelhardt, Netta",
    title = "{Into the Bulk: A Covariant Approach}",
    eprint = "1610.08516",
    archivePrefix = "arXiv",
    primaryClass = "hep-th",
    doi = "10.1103/PhysRevD.95.066005",
    journal = "Phys. Rev. D",
    volume = "95",
    number = "6",
    pages = "066005",
    year = "2017"
}

@article{Hernandez-Cuenca:2020ppu,
    author = "Hern{\'a}ndez-Cuenca, Sergio and Horowitz, Gary T.",
    title = "{Bulk reconstruction of metrics with a compact space asymptotically}",
    eprint = "2003.08409",
    archivePrefix = "arXiv",
    primaryClass = "hep-th",
    doi = "10.1007/JHEP08(2020)108",
    journal = "JHEP",
    volume = "08",
    pages = "108",
    year = "2020"
}

@article{Giddings:2019wmj,
    author = "Giddings, Steven and Weinberg, Sean",
    title = "{Gauge-invariant observables in gravity and electromagnetism: black hole backgrounds and null dressings}",
    eprint = "1911.09115",
    archivePrefix = "arXiv",
    primaryClass = "hep-th",
    reportNumber = "CERN-TH-2019-157",
    doi = "10.1103/PhysRevD.102.026010",
    journal = "Phys. Rev. D",
    volume = "102",
    number = "2",
    pages = "026010",
    year = "2020"
}

@article{Sivaramakrishnan:2025srr,
    author = "Sivaramakrishnan, Allic",
    title = "{Observer Time from Causality in Perturbative Quantum Gravity}",
    eprint = "2506.16109",
    archivePrefix = "arXiv",
    primaryClass = "hep-th",
    month = "6",
    year = "2025"
}

@article{Frob:2021ore,
    author = {Fr{\"o}b, Markus B. and Lima, William C. C.},
    title = "{Cosmological perturbations and invariant observables in geodesic lightcone coordinates}",
    eprint = "2108.11960",
    archivePrefix = "arXiv",
    primaryClass = "gr-qc",
    doi = "10.1088/1475-7516/2022/01/034",
    journal = "JCAP",
    volume = "01",
    number = "01",
    pages = "034",
    year = "2022"
}

@article{Franken:2024wmh,
  author = {Franken, Victor and Mori, Takato},
  title = {{Horizon causality from holographic scattering in asymptotically dS$_{3}$}},
  eprint = {2410.09050},
  archiveprefix = {arXiv},
  primaryclass = {hep-th},
  reportnumber = {YITP-24-133, CPHT-RR079.102024},
  doi = {10.1007/JHEP12(2024)199},
  journal = {JHEP},
  volume = {12},
  pages = {199},
  year = {2024},
}

@article{Iliesiu:2024cnh,
  author = {Iliesiu, Luca V. and Levine, Adam and Lin, Henry W. and Maxfield, Henry and Mezei, M{\'a}rk},
  title = {{On the non-perturbative bulk Hilbert space of JT gravity}},
  eprint = {2403.08696},
  archiveprefix = {arXiv},
  primaryclass = {hep-th},
  doi = {10.1007/JHEP10(2024)220},
  journal = {JHEP},
  volume = {10},
  pages = {220},
  year = {2024},
}

@article{Strohmaier:2023opz,
  author = {Strohmaier, Alexander and Witten, Edward},
  title = {{The Timelike Tube Theorem in Curved Spacetime}},
  eprint = {2303.16380},
  archiveprefix = {arXiv},
  primaryclass = {hep-th},
  doi = {10.1007/s00220-024-05009-3},
  journal = {Commun. Math. Phys.},
  volume = {405},
  number = {7},
  pages = {153},
  year = {2024},
}

@article{Borchers1961,
  author    = {Hans-Jürgen Borchers},
  title     = {Über die Vollständigkeit lorentzinvarianter Felder in einer zeitartigen Röhre},
  journal   = {Il Nuovo Cimento},
  year      = {1961},
  volume    = {19},
  pages     = {787–793},
  doi       = {10.1007/BF02733373}
}

@article{osti_4665531,
title = {A GENERALIZATION OF BORCHERS THEOREM},
author = {Araki, H},
abstractNote = {Borchers' theorem on causal dependence of rings of operators in quantum field theory was generaiized by a new method of proof, based on the uniqueness theorem for hyperbolic partial differential equations. (auth)},
doi = {},
url = {https://www.osti.gov/biblio/4665531}, journal = {Helvetica Physica Acta (Switzerland)},
volume = {Vol: 36},
place = {Country unknown/Code not available},
year = {1963},
month = {1}
}

@article{Carrozza:2022xut,
    author = "Carrozza, Sylvain and Eccles, Stefan and Hoehn, Philipp A.",
    title = "{Edge modes as dynamical frames: charges from post-selection in generally covariant theories}",
    eprint = "2205.00913",
    archivePrefix = "arXiv",
    primaryClass = "hep-th",
    doi = "10.21468/SciPostPhys.17.2.048",
    journal = "SciPost Phys.",
    volume = "17",
    number = "2",
    pages = "048",
    year = "2024"
}

@article{Giacomini:2017zju,
    author = "Giacomini, Flaminia and Castro-Ruiz, Esteban and Brukner, Caslav",
    title = "{Quantum mechanics and the covariance of physical laws in quantum reference frames}",
    eprint = "1712.07207",
    archivePrefix = "arXiv",
    primaryClass = "quant-ph",
    doi = "10.1038/s41467-018-08155-0",
    journal = "Nature Commun.",
    volume = "10",
    number = "1",
    pages = "494",
    year = "2019"
}

@article{Hoehn:2019fsy,
    author = "Hoehn, Philipp A. and Smith, Alexander R. H. and Lock, Maximilian P. E.",
    title = "{Trinity of relational quantum dynamics}",
    eprint = "1912.00033",
    archivePrefix = "arXiv",
    primaryClass = "quant-ph",
    doi = "10.1103/PhysRevD.104.066001",
    journal = "Phys. Rev. D",
    volume = "104",
    number = "6",
    pages = "066001",
    year = "2021"
}

@article{Vanrietvelde:2018pgb,
    author = "Vanrietvelde, Augustin and Hoehn, Philipp A. and Giacomini, Flaminia and Castro-Ruiz, Esteban",
    title = "{A change of perspective: switching quantum reference frames via a perspective-neutral framework}",
    eprint = "1809.00556",
    archivePrefix = "arXiv",
    primaryClass = "quant-ph",
    doi = "10.22331/q-2020-01-27-225",
    journal = "Quantum",
    volume = "4",
    pages = "225",
    year = "2020"
}

@article{delaHamette:2020dyi,
    author = "de la Hamette, Anne-Catherine and Galley, Thomas D.",
    title = "{Quantum reference frames for general symmetry groups}",
    eprint = "2004.14292",
    archivePrefix = "arXiv",
    primaryClass = "quant-ph",
    doi = "10.22331/q-2020-11-30-367",
    journal = "Quantum",
    volume = "4",
    pages = "367",
    year = "2020"
}

@article{Lowe:1995ac,
    author = "Lowe, David A. and Polchinski, Joseph and Susskind, Leonard and Thorlacius, Larus and Uglum, John",
    title = "{Black hole complementarity versus locality}",
    eprint = "hep-th/9506138",
    archivePrefix = "arXiv",
    reportNumber = "NSF-ITP-95-47, UCSBTH-95-12, SU-ITP-95-13",
    doi = "10.1103/PhysRevD.52.6997",
    journal = "Phys. Rev. D",
    volume = "52",
    pages = "6997--7010",
    year = "1995"
}

@article{Herderschee:2025nsb,
    author = "Herderschee, Aidan and Kudler-Flam, Jonah",
    title = "{Stringy algebras, stretched horizons, and quantum-connected wormholes}",
    eprint = "2510.01556",
    archivePrefix = "arXiv",
    primaryClass = "hep-th",
    doi = "10.1007/JHEP04(2026)117",
    journal = "JHEP",
    volume = "04",
    pages = "117",
    year = "2026"
}

@article{Gesteau:2024rpt,
    author = "Gesteau, Elliott and Liu, Hong",
    title = "{Toward stringy horizons}",
    eprint = "2408.12642",
    archivePrefix = "arXiv",
    primaryClass = "hep-th",
    reportNumber = "MIT-CTP/5751",
    month = "8",
    year = "2024"
}
\end{document}